%% file: main.tex
\pdfoutput=1
\documentclass[10pt,cameraready]{ieeeconf}

\usepackage{amsfonts}

\usepackage{amsthm}
\usepackage{booktabs}
\usepackage{multirow}
\usepackage{colortbl}
\usepackage{microtype}

\newtheorem{proposition}{Proposition}

\renewcommand{\dbltopfraction}{0.88}
\renewcommand{\topfraction}{0.88}
\renewcommand{\textfraction}{0.08}
\renewcommand{\dblfloatpagefraction}{0.82}
\definecolor{ProTint}{HTML}{EDF5F6}
\definecolor{ProTeal}{HTML}{1B6B72}

\input{generated/macros_numbers}

\title{ProCal-Omni: Zero-Eviction Calibration for Duration-Driven Modality Starvation in Audio-Visual LLMs}

\makeatletter
\@namedef{ieeeconf@affiliationmark@eq}{*}
\@namedef{ieeeconf@affiliationmark@corr}{\unexpanded{\dag}}
\renewcommand{\ieeeconf@printtitleblock}{%
  \ieeeconf@printauthors
  \vskip 0.45\baselineskip
  \ieeeconf@printaffiliations
}
\renewcommand{\ieeeconf@@maketitle}{%
  \newpage
  \vskip 0.25\baselineskip
  \centering
  {\huge \@title\par}
  \vskip 0.55\baselineskip
  \ieeeconf@printtitleblock
  \vskip 0.85em
}
\makeatother

\addauthor{Zhiruo Zhou}{1,2,eq}
\addauthor{Zelin Li}{1,eq,corr}
\addauthor{Xiwen Chen}{1,3,eq}
\addauthorbreak{Yinghao Wang}{4}
\addauthor{Kangkang Dong}{1}
\addauthor{Xiaojun Zhu}{1}
\addauthor{Houde Liu}{1,corr}

\addaffiliation{1}{Tsinghua University}
\addaffiliation{2}{Wuhan University of Technology}
\addaffiliationbreak{3}{Shanghai Jiao Tong University}
\addaffiliation{4}{Harbin Institute of Technology, Shenzhen}

\firstcolumnfootnote{\raggedright\textsuperscript{*}Equal contribution. \textsuperscript{\dag}Corresponding authors.}

\begin{document}

\maketitle

\begin{abstract}
Audio-visual Omnimodal Large Language Models (Omni-LLMs) pair linear acoustic streams with capped visual frame budgets. This tokenization asymmetry reverses modality dominance across clip duration. Dense visual patches dilute sparse speech cues in short clips, whereas linear audio streams overwhelm fixed visual frames in long videos. Existing training-free methods either evict key-value (KV) states permanently, run costly multi-pass decoding, or amplify only one modality. We introduce ProCal-Omni, a zero-tuning, single-pass, zero-KV-eviction controller anchored at audio-visual token parity. It unites early global-layer minority logit calibration via Prefix-Split attention and fused Triton decoding with pure-CPU matched-budget frame reallocation on short clips. Across Dense, Hybrid, and Sparse MoE backbones and four public benchmarks, ProCal-Omni delivers consistent bidirectional accuracy gains on starved regimes, stays neutral on balanced workloads, and preserves shared-prefix KV reuse. Leaving prefix KV bit-identical with zero extra persistent KV VRAM, it caps GPU prefill overhead under 1.1\% and brings 30-min fused decoding within 2.0\%.
\end{abstract}

\input{sections/01_intro}
\input{sections/02_related}
\input{sections/03_method}

\input{sections/04_experiments}
\input{sections/05_conclusion}

\bibliographystyle{IEEEtran}
\bibliography{refs}

\clearpage
\renewcommand{\dbltopfraction}{0.96}
\renewcommand{\topfraction}{0.96}
\renewcommand{\textfraction}{0.04}
\renewcommand{\dblfloatpagefraction}{0.88}
\setcounter{dbltopnumber}{3}
\setcounter{totalnumber}{5}
\setcounter{table}{-1}
\setcounter{figure}{0}
\setcounter{equation}{0}
\renewcommand{\thetable}{S\arabic{table}}
\renewcommand{\thefigure}{S\arabic{figure}}
\renewcommand{\theequation}{S\arabic{equation}}
\renewcommand{\theHtable}{SuppTable.\arabic{table}}
\renewcommand{\theHfigure}{SuppFigure.\arabic{figure}}
\renewcommand{\theHequation}{SuppEq.\arabic{equation}}

\input{sections/06_appendix}

\end{document}

%% file: generated/macros_numbers.tex
\newcommand{\NumQwenTwoDoBase}{56.73} 
\newcommand{\NumQwenTwoDoBspcAll}{58.40} 
\newcommand{\NumQwenTwoDoBspcEarly}{57.64} 
\newcommand{\NumQwenTwoDoProcal}{59.40} 
\newcommand{\NumQwenTwoDoProcalD}{+2.67} 
\newcommand{\NumQwenTwoVmBase}{64.67} 
\newcommand{\NumQwenTwoVmBspcAll}{64.33} 
\newcommand{\NumQwenTwoVmBspcEarly}{65.89} 
\newcommand{\NumQwenTwoVmProcal}{65.78} 
\newcommand{\NumQwenTwoVmlBase}{54.00} 
\newcommand{\NumQwenTwoVmlBspcAll}{52.33} 
\newcommand{\NumQwenTwoVmlBspcEarly}{56.33} 
\newcommand{\NumQwenTwoVmlProcal}{56.33} 
\newcommand{\NumQwenTwoPoolBase}{60.13} 
\newcommand{\NumQwenTwoPoolBspcAll}{60.94} 
\newcommand{\NumQwenTwoPoolBspcAllD}{+0.81} 
\newcommand{\NumQwenTwoPoolBspcAllP}{0.1074} 
\newcommand{\NumQwenTwoPoolBspcEarly}{61.18} 
\newcommand{\NumQwenTwoPoolBspcEarlyD}{+1.05} 
\newcommand{\NumQwenTwoPoolBspcEarlyP}{0.0108} 
\newcommand{\NumQwenTwoPoolProcal}{62.14} 
\newcommand{\NumQwenTwoPoolProcalD}{+2.00} 
\newcommand{\NumQwenTwoPoolProcalP}{0.0042} 
\newcommand{\NumQwenTwoPoolProcalCiLo}{+0.67} 
\newcommand{\NumQwenTwoPoolProcalCiHi}{+3.34} 
\newcommand{\NumQwenTwoHolmP}{0.0294} 
\newcommand{\NumQwenTwoPfaRate}{62.2} 
\newcommand{\NumGemFourDoBase}{63.32} 
\newcommand{\NumGemFourDoBspcAll}{63.41} 
\newcommand{\NumGemFourDoBspcEarly}{64.08} 
\newcommand{\NumGemFourDoProcal}{66.58} 
\newcommand{\NumGemFourDoProcalD}{+3.26} 
\newcommand{\NumGemFourVmBase}{68.22} 
\newcommand{\NumGemFourVmBspcAll}{69.33} 
\newcommand{\NumGemFourVmBspcEarly}{70.11} 
\newcommand{\NumGemFourVmProcal}{70.00} 
\newcommand{\NumGemFourVmlBase}{55.67} 
\newcommand{\NumGemFourVmlBspcAll}{60.00} 
\newcommand{\NumGemFourVmlBspcEarly}{61.67} 
\newcommand{\NumGemFourVmlProcal}{61.67} 
\newcommand{\NumGemFourPoolBase}{65.43} 
\newcommand{\NumGemFourPoolBspcAll}{65.95} 
\newcommand{\NumGemFourPoolBspcAllD}{+0.52} 
\newcommand{\NumGemFourPoolBspcAllP}{0.3972} 
\newcommand{\NumGemFourPoolBspcEarly}{66.67} 
\newcommand{\NumGemFourPoolBspcEarlyD}{+1.24} 
\newcommand{\NumGemFourPoolBspcEarlyP}{0.0314} 
\newcommand{\NumGemFourPoolProcal}{68.05} 
\newcommand{\NumGemFourPoolProcalD}{+2.62} 
\newcommand{\NumGemFourPoolProcalP}{0.0002} 
\newcommand{\NumGemFourPoolProcalCiLo}{+1.12} 
\newcommand{\NumGemFourPoolProcalCiHi}{+4.07} 
\newcommand{\NumGemFourHolmP}{0.0018} 
\newcommand{\NumGemFourPfaRate}{62.9} 
\newcommand{\NumQwenThreeDoBase}{69.51} 
\newcommand{\NumQwenThreeDoBspcAll}{70.34} 
\newcommand{\NumQwenThreeDoBspcEarly}{70.59} 
\newcommand{\NumQwenThreeDoProcal}{71.26} 
\newcommand{\NumQwenThreeDoProcalD}{+1.75} 
\newcommand{\NumQwenThreeVmBase}{71.56} 
\newcommand{\NumQwenThreeVmBspcAll}{71.33} 
\newcommand{\NumQwenThreeVmBspcEarly}{72.11} 
\newcommand{\NumQwenThreeVmProcal}{72.56} 
\newcommand{\NumQwenThreeVmlBase}{64.00} 
\newcommand{\NumQwenThreeVmlBspcAll}{62.67} 
\newcommand{\NumQwenThreeVmlBspcEarly}{64.33} 
\newcommand{\NumQwenThreeVmlProcal}{64.33} 
\newcommand{\NumQwenThreePoolBase}{70.39} 
\newcommand{\NumQwenThreePoolBspcAll}{70.77} 
\newcommand{\NumQwenThreePoolBspcAllD}{+0.38} 
\newcommand{\NumQwenThreePoolBspcAllP}{0.4834} 
\newcommand{\NumQwenThreePoolBspcEarly}{71.24} 
\newcommand{\NumQwenThreePoolBspcEarlyD}{+0.86} 
\newcommand{\NumQwenThreePoolBspcEarlyP}{0.0556} 
\newcommand{\NumQwenThreePoolProcal}{71.82} 
\newcommand{\NumQwenThreePoolProcalD}{+1.43} 
\newcommand{\NumQwenThreePoolProcalP}{0.0312} 
\newcommand{\NumQwenThreePoolProcalCiLo}{+0.14} 
\newcommand{\NumQwenThreePoolProcalCiHi}{+2.74} 
\newcommand{\NumQwenThreeHolmP}{0.1560} 
\newcommand{\NumQwenThreePfaRate}{71.4} 
\newcommand{\NumGrandDoBase}{63.19} 
\newcommand{\NumGrandDoBspcAll}{64.05} 
\newcommand{\NumGrandDoBspcEarly}{64.10} 
\newcommand{\NumGrandDoProcal}{65.75} 
\newcommand{\NumGrandVmBase}{68.15} 
\newcommand{\NumGrandVmBspcAll}{68.33} 
\newcommand{\NumGrandVmBspcEarly}{69.37} 
\newcommand{\NumGrandVmProcal}{69.44} 
\newcommand{\NumGrandVmlBase}{57.89} 
\newcommand{\NumGrandVmlBspcAll}{58.33} 
\newcommand{\NumGrandVmlBspcEarly}{60.78} 
\newcommand{\NumGrandVmlProcal}{60.78} 
\newcommand{\NumGrandPoolBase}{65.32} 
\newcommand{\NumGrandPoolBspcAll}{65.89} 
\newcommand{\NumGrandPoolBspcAllD}{+0.57} 
\newcommand{\NumGrandPoolBspcAllP}{0.0826} 
\newcommand{\NumGrandPoolBspcEarly}{66.36} 
\newcommand{\NumGrandPoolBspcEarlyD}{+1.05} 
\newcommand{\NumGrandPoolBspcEarlyP}{0.0004} 
\newcommand{\NumGrandPoolProcal}{67.33} 
\newcommand{\NumGrandPoolProcalD}{+2.02} 
\newcommand{\NumGrandPoolProcalCiLo}{+1.20} 
\newcommand{\NumGrandPoolProcalCiHi}{+2.85} 
\newcommand{\NumGemAttrVsUnifD}{+3.25} 
\newcommand{\NumGemAttrVsUnifP}{0.0066} 
\newcommand{\NumAvcdBaseMs}{1418.7} 
\newcommand{\NumAvcdBspcMs}{1430.4} 
\newcommand{\NumAvcdFourxMs}{5187.9} 
\newcommand{\NumAvcdBspcAcc}{53.27} 
\newcommand{\NumAvcdBspcD}{+2.00} 
\newcommand{\NumAvcdBspcP}{0.0098} 
\newcommand{\NumAvcdLowAcc}{51.64} 
\newcommand{\NumAvcdHighAcc}{56.55} 
\newcommand{\NumAvcdHighD}{+5.27} 
\newcommand{\NumAvcdStackAcc}{57.09} 
\newcommand{\NumAvcdStackD}{+5.82} 
\newcommand{\NumAvcdStackMargD}{+0.55} 
\newcommand{\NumAvcdStackMargP}{0.56} 
\newcommand{\NumFourBenchBase}{48.87} 
\newcommand{\NumFourBenchProcal}{49.35} 
\newcommand{\NumFourBenchD}{+0.48} 
\newcommand{\NumFourBenchP}{0.1352} 
\newcommand{\NumWsD}{-0.32} 
\newcommand{\NumVhD}{+0.11} 
\newcommand{\NumVhMedianR}{2.36} 
\newcommand{\NumGenQwenVmD}{+3.33} 
\newcommand{\NumGenQwenHalluD}{+2.22} 
\newcommand{\NumGenQwenDoD}{-0.50} 
\newcommand{\NumGenQwenMaxRep}{0.0015} 
\newcommand{\NumGenGemHalluD}{+3.33} 
\newcommand{\NumGenGemVmBase}{43.33} 
\newcommand{\NumGenGemVmProcal}{58.00} 
\newcommand{\NumGenGemVmD}{+14.67} 
\newcommand{\NumGenGemRepBase}{0.153} 
\newcommand{\NumGenGemRepProcal}{0.062} 
\newcommand{\NumGenGemPairedAcc}{62.75} 
\newcommand{\NumGenGemPairedN}{102} 
\newcommand{\NumWbQwenAudBoost}{1.98} 
\newcommand{\NumWbQwenVisBoost}{6.26} 
\newcommand{\NumWbGemAudBoost}{1.91} 
\newcommand{\NumWbGemVisBoost}{3.56} 
\newcommand{\NumWbGemMajMin}{79.4} 
\newcommand{\NumWbQwenThreeJsOne}{0.0606} 
\newcommand{\NumWbQwenThreeJsTwo}{0.0193} 
\newcommand{\NumWbQwenThreeJsThree}{0.0362} 
\newcommand{\NumWbQwenThreeJsFour}{0.0459} 
\newcommand{\NumCpuPfaThirtyMs}{185} 
\newcommand{\NumQPreCalA}{849} 
\newcommand{\NumQPreCalStdA}{4} 
\newcommand{\NumQPrePctA}{+0.60} 
\newcommand{\NumQPreCalB}{1466} 
\newcommand{\NumQPreCalStdB}{6} 
\newcommand{\NumQPrePctB}{+0.63} 
\newcommand{\NumQPreCalC}{3555} 
\newcommand{\NumQPreCalStdC}{11} 
\newcommand{\NumQPrePctC}{+0.40} 
\newcommand{\NumQPreCalD}{11499} 
\newcommand{\NumQPreCalStdD}{4} 
\newcommand{\NumQPrePctD}{+0.23} 
\newcommand{\NumQPreCalE}{12540} 
\newcommand{\NumQPreCalStdE}{14} 
\newcommand{\NumQPrePctE}{+0.21} 
\newcommand{\NumGPreCalA}{1199} 
\newcommand{\NumGPreCalStdA}{3} 
\newcommand{\NumGPrePctA}{-0.09} 
\newcommand{\NumGDecCalA}{69.9} 
\newcommand{\NumGDecCalStdA}{0.9} 
\newcommand{\NumGDecPctA}{+1.2} 
\newcommand{\NumGPreCalB}{2297} 
\newcommand{\NumGPreCalStdB}{10} 
\newcommand{\NumGPrePctB}{-0.50} 
\newcommand{\NumGDecCalB}{70.0} 
\newcommand{\NumGDecCalStdB}{0.1} 
\newcommand{\NumGDecPctB}{+0.9} 
\newcommand{\NumGPreCalC}{5765} 
\newcommand{\NumGPreCalStdC}{15} 
\newcommand{\NumGPrePctC}{+0.71} 
\newcommand{\NumGDecCalC}{72.5} 
\newcommand{\NumGDecCalStdC}{0.3} 
\newcommand{\NumGDecPctC}{+1.1} 
\newcommand{\NumGPreCalD}{15022} 
\newcommand{\NumGPreCalStdD}{25} 
\newcommand{\NumGPrePctD}{+1.06} 
\newcommand{\NumGDecCalD}{72.5} 
\newcommand{\NumGDecCalStdD}{2.0} 
\newcommand{\NumGDecPctD}{-9.4} 
\newcommand{\NumGPreCalE}{17461} 
\newcommand{\NumGPreCalStdE}{90} 
\newcommand{\NumGPrePctE}{-2.26} 
\newcommand{\NumGDecCalE}{94.8} 
\newcommand{\NumGDecCalStdE}{2.0} 
\newcommand{\NumGDecPctE}{+8.9} 
\newcommand{\NumFlexBaseMs}{85.21} 
\newcommand{\NumFlexPsMs}{87.77} 
\newcommand{\NumFlexKernMs}{104.65} 
\newcommand{\NumFlexBaseMb}{227.5} 
\newcommand{\NumFlexKernMb}{231.0} 
\newcommand{\NumGrandEarlyVsAllBspcD}{+0.48} 
\newcommand{\NumGrandEarlyVsAllBspcP}{0.0220} 
\newcommand{\NumWsLowBspcD}{+1.57} 
\newcommand{\NumWsMidLowProcalD}{-0.60} 
\newcommand{\NumFlexPsMb}{451.2} 
\newcommand{\NumTritonKernMs}{0.2145} 
\newcommand{\NumTritonKernSpeedup}{7.76} 
\newcommand{\NumTritonKernMb}{0.007} 
\newcommand{\NumTritonDecA}{31.3} 
\newcommand{\NumTritonDecStdA}{0.2} 
\newcommand{\NumTritonDecPctA}{+4.4} 
\newcommand{\NumTritonDecB}{31.8} 
\newcommand{\NumTritonDecStdB}{0.9} 
\newcommand{\NumTritonDecPctB}{+5.5} 
\newcommand{\NumTritonDecC}{31.2} 
\newcommand{\NumTritonDecStdC}{0.3} 
\newcommand{\NumTritonDecPctC}{+3.6} 
\newcommand{\NumTritonDecD}{31.1} 
\newcommand{\NumTritonDecStdD}{0.3} 
\newcommand{\NumTritonDecPctD}{+2.3} 
\newcommand{\NumTritonDecE}{31.5} 
\newcommand{\NumTritonDecStdE}{0.2} 
\newcommand{\NumTritonDecPctE}{+1.96} 
\newcommand{\NumTritonDecPctEOne}{+2.0} 
\newcommand{\NumEagerDecPctMax}{+45.3} 
\newcommand{\NumMtBaseAll}{64.44} 
\newcommand{\NumMtSkFiftyAll}{63.33} 
\newcommand{\NumMtSkTwentyFiveAll}{61.44} 
\newcommand{\NumMtProcalAll}{66.00} 
\newcommand{\NumMtProcalAllD}{+1.56} 
\newcommand{\NumMtProcalAllP}{0.0444} 
\newcommand{\NumMtSkTwentyFiveFuD}{-4.33} 
\newcommand{\NumMtProcalVsSkFiftyAllD}{+2.67} 
\newcommand{\NumMtProcalVsSkTwentyFiveAllD}{+4.56} 
\newcommand{\NumMtProcalVsSkTwentyFiveFuD}{+6.17} 
\newcommand{\NumMtProcalVsSkFiftyFuD}{+3.33} 
\newcommand{\NumMtProcalVsSkFiftyFuP}{0.0024} 
\newcommand{\NumMtPrefillMs}{2057} 
\newcommand{\NumMtFuBaseMs}{70.1} 
\newcommand{\NumMtFuProcalMs}{72.2} 
\newcommand{\NumGemWsProcalD}{+2.21} 
\newcommand{\NumGemWsProcalP}{0.0522} 
\newcommand{\NumGemWsLongD}{+8.70} 
\newcommand{\NumGemWsLongP}{0.0378} 
\newcommand{\NumGemVhProcalD}{-0.40} 
\newcommand{\NumGemVhProcalP}{0.7472} 
\newcommand{\NumGemFourBenchBase}{56.78} 
\newcommand{\NumGemFourBenchProcal}{58.87} 
\newcommand{\NumGemFourBenchD}{+2.08} 
\newcommand{\NumGemFourBenchP}{0.0002} 
\newcommand{\NumDoTaskEvSeqD}{+4.14} 
\newcommand{\NumDoTaskEvSeqP}{0.0026} 
\newcommand{\NumDoTaskCtxD}{+3.63} 
\newcommand{\NumDoTaskCtxP}{0.0252} 
\newcommand{\NumDoTaskAvAlignD}{+3.08} 
\newcommand{\NumDoTaskAvAlignP}{0.0416} 
\newcommand{\NumWsTaskEvRecD}{+4.10} 
\newcommand{\NumWsTaskAudLocD}{+3.33} 
\newcommand{\NumWsTaskTempLocD}{-4.17} 
\newcommand{\NumVhCpuVocalHit}{70.47} 
\newcommand{\NumVhCpuRmsHit}{60.04} 
\newcommand{\NumVhCpuVsRmsP}{0.0088} 
\newcommand{\NumAvcdLatencyOverheadPct}{+0.83} 
\newcommand{\NumAvcdSlowdownVsBase}{3.66} 
\newcommand{\NumFlexDeltaMb}{+3.5} 
\newcommand{\NumNestedCvGap}{+0.10} 
\newcommand{\NumMtReuseSpeedup}{28.5} 

%% file: sections/01_intro.tex
\section{Introduction}
\label{sec:intro}

\begin{figure*}[t]
  \centering
  \includegraphics[width=\textwidth]{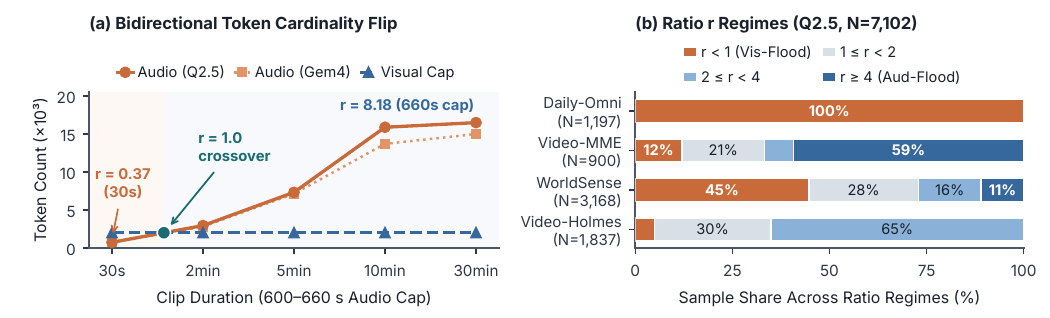}
  \caption{Motivation for bidirectional calibration. (a) Measured prompt token counts invert across count parity $r = 1.0$ from $30$\,s to $30$\,min under $600$--$660$\,s audio caps. (b) Token-ratio regime shares across four public audio-visual benchmarks ($N = 7{,}102$; orange marks $r < 1$).}
  \label{fig:teaser}
\end{figure*}

Feed a $30$\,s video clip to an audio-visual Omnimodal Large Language Model (Omni-LLM), and visual patches outnumber acoustic tokens nearly three to one, drowning sparse speech inside softmax attention. Feed the same model a $30$\,min video, and the skew flips: linear audio floods the context window and starves the capped visual frame budget (Fig.~\ref{fig:teaser}(a)). This reversal reflects a structural tokenization mismatch across dense~\cite{qwen25omni}, hybrid~\cite{gemma4}, and sparse Mixture-of-Experts (MoE) backbones~\cite{qwen3omni}. Acoustic encoders emit tokens linearly at $13$--$25$\,Hz up to model windows ($600$--$660$\,s from onset), whereas visual tokens stay capped near $N_V \approx 1{,}760$--$2{,}112$.

Across durations, $r = N_A / N_V$ climbs from $0.37$ to a typical capped plateau of $8.18$, reaching $8.93$ across aspect ratios. It crosses count parity near $1.3$--$1.5$\,min. On short clips, uniform frame grids also skip brief visual cues aligned with vocal emphasis. On long videos, thousands of audio keys dominate the attention denominator, while downsampling long audio degrades speech and acoustic fidelity. Across four benchmarks totaling $7{,}102$ queries (Fig.~\ref{fig:teaser}(b)), real workloads span both starved extremes and balanced middle regimes.

Training-free methods face a three-way deadlock across latency, memory fidelity, and directional coverage. Token pruning and Key-Value (KV) eviction~\cite{snapkv,speechprune,omnizip,omnifocus} discard context permanently, risking erasure of evidence for unseen follow-up turns. Audio-Visual Contrastive Decoding (AVCD)~\cite{avcd} keeps full KV states via masked passes, yet incurs $3.66\times$ latency across four passes. Single-pass logit rules either rescale logits uniformly~\cite{logn} or amplify only vision~\cite{pai}, leaving bidirectional starvation unresolved when the minority modality swaps.

Our insight is that duration-driven skew enters early attention as an exact $\log r$ partition bias, mitigated without weight updates or KV deletion while deeper layers~\cite{streamingllm} stay uncalibrated. We introduce \textbf{ProCal-Omni} (\textbf{Pro}sodic-\textbf{Cal}ibrated \textbf{Omni}-LLM), a zero-tuning single-pass controller anchored at count parity $r = 1.0$ uniting \textbf{B}idirectional \textbf{S}oftmax \textbf{P}artition \textbf{C}alibration (\textbf{B-SPC}) with a pure-CPU \textbf{P}aralinguistic \textbf{F}rame \textbf{A}llocator (\textbf{PFA}). Our contributions are threefold:
\begin{itemize}
\item \textbf{Bidirectional Starvation Mechanism.} We diagnose duration-driven token inversion across Omni-LLM families and show analytically that a closed-form early global-layer minority shift recovers starved mass while preserving rankings within $\mathcal{I}_{\mathrm{maj}} \cup \mathcal{I}_O$.
\item \textbf{Zero-Eviction Execution and Prosodic Alignment.} We implement single-pass calibration via Prefix-Split attention and fused Triton decoding leaving prefix KV bit-identical with zero extra persistent KV memory, paired with matched-budget CPU frame placement on short clips.
\item \textbf{Cross-Architecture Validation and Boundaries.} Across Dense, Hybrid, and Sparse MoE models, one fixed rule lifts audio-visual accuracy and preserves shared-prefix KV reuse. It occupies a strong $1\times$ Pareto point against 4-pass decoding and maps operating boundaries across four public benchmarks.
\end{itemize}

%% file: sections/02_related.tex
\section{Related Work}
\label{sec:related}

\textbf{Token Compression and Contrastive Decoding in Omni-LLMs.}
Long audio-visual sequences strain memory, motivating token compression. Training-free methods compress cached KV states post-prefill for faster decoding~\cite{snapkv}, prune speech tokens~\cite{speechprune}, or drop multimodal tokens via audio-guided~\cite{omnizip} and query-guided~\cite{omnifocus} scoring, whereas learned compressors~\cite{omnisift,avoc} train extra filtering modules. Yet irreversible token removal discards context required by unseen follow-up turns. Conversely, contrastive decoding~\cite{vcd,avcd} keeps full KV caches by contrasting masked passes, but 4-pass Audio-Visual Contrastive Decoding (AVCD)~\cite{avcd} incurs $3.66\times$ latency. ProCal-Omni takes a single-pass, zero-eviction path that leaves prefix KV caches intact at low overhead.

\textbf{Logit Calibration and Acoustic Frame Selection.}
Prior-based logit adjustment offsets class-count imbalance in classification~\cite{logitadj}. Training-free attention methods adjust inference directly: LogN-Scaling~\cite{logn} rescales logits uniformly by length, and Paying More Attention to Image (PAI)~\cite{pai} boosts only vision. OutRo~\cite{outro} modulates attention sinks~\cite{streamingllm} during decoding rather than addressing bidirectional audio--visual skew in early global layers. On the input side, adaptive visual samplers~\cite{aks} rely on vision-language scorers, loudness heuristics emphasize background transients, and automatic speech recognition (ASR) adds GPU cost. Pure-CPU PFA avoids GPU overhead via YIN pitch tracking~\cite{yin} and activity-pause boundaries under a matched visual budget.

%% file: sections/03_method.tex
\section{Method: ProCal-Omni}
\label{sec:method}

\begin{figure*}[t]
  \centering
  \includegraphics[width=\textwidth]{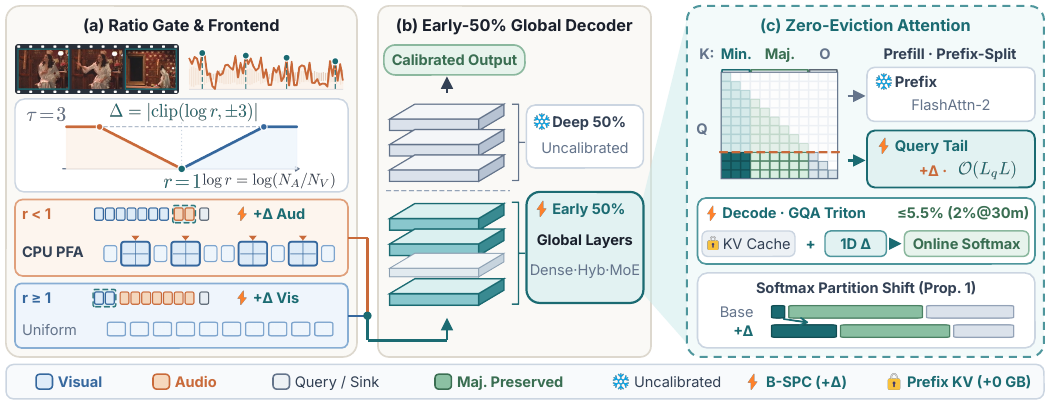}
  \caption{Architecture of ProCal-Omni. (a) Clipped $\log r$ gate routes short clips ($r < 1$) to matched-budget CPU PFA with audio calibration and long videos ($r \ge 1$) to uniform frames with visual calibration. (b) Early-50\% global layers are calibrated while local-window and deep layers stay uncalibrated. (c) Prefix-Split prefill and zero-mask Triton decode ($\le 5.5\%$, $2.0\%$ @ $30$\,min) keep prefix KV intact.}
  \label{fig:arch}
\end{figure*}

Figure~\ref{fig:arch} outlines \textbf{ProCal-Omni}. Every pass depends strictly on prompt counts $(N_A, N_V)$, requiring zero weight updates, zero per-model tuning, and zero KV eviction.

\subsection{Bidirectional Softmax Partition Calibration (B-SPC)}
\label{sec:bspc}

Consider an attention head computing scores from query $q \in \mathbb{R}^{d}$ over a prompt of length $L$ partitioned into audio keys $\mathcal{I}_A$ ($|\mathcal{I}_A| = N_A$), visual keys $\mathcal{I}_V$ ($|\mathcal{I}_V| = N_V$), and text or system keys $\mathcal{I}_O$. Let $s_j = q^\top k_j / \sqrt{d}$ be the raw logit for key $j$, and define partition sums $Z_m = \sum_{j \in \mathcal{I}_m} e^{s_j} = N_m \bar{\phi}_m$ for $m \in \{A, V, O\}$, where $\bar{\phi}_m$ is mean exponential affinity. With total partition $Z = Z_A + Z_V + Z_O$ and modality attention mass $M_m = Z_m / Z$, the log audio-to-visual mass ratio decomposes exactly as
\begin{equation}
  \log \frac{M_A}{M_V}
  = \log \frac{Z_A}{Z_V}
  = \underbrace{\log \frac{N_A}{N_V}}_{\text{cardinality skew } \log r}
    + \log \frac{\bar{\phi}_A}{\bar{\phi}_V}.
  \label{eq:partition}
\end{equation}
Even under equal semantic relevance ($\bar{\phi}_A = \bar{\phi}_V$), softmax scales modality mass directly by $r = N_A / N_V$: short clips shrink audio mass, while long videos starve vision.

To counter this skew without hurting dominant cues, B-SPC sets $\mathcal{I}_{\min} = \mathcal{I}_A$ for $r < 1$ and $\mathcal{I}_V$ for $r \ge 1$, adding a bounded scalar shift only to minority keys:
\begin{equation}
  \begin{aligned}
    \Delta_{\mathrm{cal}} &= \beta\,\bigl|\mathrm{clip}\bigl(\log r,\, -\tau,\, \tau\bigr)\bigr|, \\
    \tilde{s}_j &= s_j + \Delta_{\mathrm{cal}}\,\mathbf{1}[j \in \mathcal{I}_{\min}].
  \end{aligned}
  \label{eq:shift}
\end{equation}
We fix parity anchors $\beta = 1.0$ and $\tau = 3.0$ across architectures without amplitude search. Setting $\beta = 1.0$ cancels $\log r$ directly, while $|\log r| < 2.71$ across all benchmarks so $\tau = 3.0$ ($e^{3} \approx 20\times$) never saturates. Near parity ($r \approx 1$), $\Delta_{\mathrm{cal}}$ vanishes smoothly, leaving balanced clips undisturbed.

\begin{proposition}[Single-Layer Softmax Amplification and Retention]
\label{prop:bspc}
For a single softmax head with fixed pre-softmax logits $\{s_j\}$, let $M_{\min} = Z_{\min} / Z$ and $M_{\mathrm{maj}} = Z_{\mathrm{maj}} / Z$ be uncalibrated minority and majority masses ($Z = Z_{\min} + Z_{\mathrm{maj}} + Z_O$). Adding a uniform shift $\Delta_{\mathrm{cal}} \ge 0$ strictly onto $\mathcal{I}_{\min}$ yields exact calibrated masses
\begin{equation}
  \begin{aligned}
    \tilde{M}_{\min} &= \frac{e^{\Delta_{\mathrm{cal}}} M_{\min}}{1 + (e^{\Delta_{\mathrm{cal}}} - 1) M_{\min}}, \\
    \frac{\tilde{M}_{\mathrm{maj}}}{M_{\mathrm{maj}}} &= \frac{1}{1 + (e^{\Delta_{\mathrm{cal}}} - 1) M_{\min}}.
  \end{aligned}
  \label{eq:prop}
\end{equation}
Moreover, $\tilde{M}_{\min}$ increases strictly with $\Delta_{\mathrm{cal}}$, recovers exact parity ($\tilde{Z}_A / \tilde{Z}_V = \bar{\phi}_A / \bar{\phi}_V$) whenever $\beta = 1$ and $|\log r| \le \tau$, and preserves relative rankings of all keys in $\mathcal{I}_{\mathrm{maj}} \cup \mathcal{I}_O$.
\end{proposition}

The complete proof and PFA coverage intuition appear in Appendix~\ref{app:theory}. Because text and sink tokens absorb substantial early mass ($M_{\min} \ll 1$), the single-layer factor $1 + (e^{\Delta_{\mathrm{cal}}} - 1) M_{\min}$ stays bounded, though multi-layer residual coupling lowers empirical retention below this single-layer bound (Table~\ref{tab:s4_whitebox}). Boosting $\mathcal{I}_{\min}$ therefore recovers starved mass cleanly, whereas penalizing $\mathcal{I}_{\mathrm{maj}}$ diverts freed mass into $\mathcal{I}_O$ and degrades accuracy (Appendix~\ref{app:proof}).

\subsection{Early-50\% Global Layer Rule and Prefix-Split SDPA}
\label{sec:prefixsplit}

Early global layers route cross-modal tokens broadly, whereas deeper layers consolidate language reasoning and attention sinks~\cite{streamingllm,outro}. We calibrate one architecture-agnostic set $\mathcal{G}_{\mathrm{early}}$ spanning the earliest $50\%$ of global full-attention layers: layers $0$--$13$ in Qwen2.5-Omni-7B, global layers $\{5, 11, 17, 23\}$ in hybrid Gemma-4-12B, and layers $0$--$23$ in Qwen3-Omni-30B-A3B. Local sliding-window layers attend locally without global pooling and stay untouched. Disjoint attention-parity probes across dense and MoE decoders confirm that modality separation peaks in this early half before converging in deeper layers.

Passing a dense $L \times L$ additive bias into scaled dot-product attention (SDPA) incurs $O(L^2)$ memory and disables FlashAttention-2~\cite{flashattn2}. \textbf{Prefix-Split SDPA} splits prefill queries at the question boundary $q_{\mathrm{start}}$ (Fig.~\ref{fig:arch}(c)). Prefix queries $[0, q_{\mathrm{start}})$ run unmodified through native FlashAttention-2, leaving prefix KV ($< q_{\mathrm{start}}$) bit-identical with $+0.00$\,GB persistent KV VRAM for shared-prefix reuse while query-tail states reflect early-layer shifts. Only the short tail $[q_{\mathrm{start}}, L)$ of length $L_q = L - q_{\mathrm{start}}$ applies $+\Delta_{\mathrm{cal}}$ over $\mathcal{I}_{\min}$, cutting mask cost from $O(L^2)$ to $O(L_q L)$. During decoding ($q_{\mathrm{len}} = 1$), our zero-mask grouped-query attention (GQA) Triton FlashDecode kernel injects cached 1D bias in registers during online softmax, paired with a FlexAttention~\cite{flexattn} check (Table~\ref{tab:s5_kernel}).

\subsection{Paralinguistic Frame Allocator (PFA) and Unified Ratio Gate}
\label{sec:pfa}

On vision-flooded short clips ($r < 1$), uniform grids often miss brief visual cues tied to vocal events. Pure-CPU \textbf{PFA} builds an acoustic saliency curve over $0.5$\,s bins from 16\,kHz mono audio. YIN~\cite{yin} searches $75$--$450$\,Hz and gates voiced fundamental frequency $f_0(t)$ over $80$--$440$\,Hz. We normalize clip-median pitch deviation $\tilde{p}(t) = \mathrm{norm}(|\log_2 f_0(t) - \mathrm{median}(\log_2 f_0)|)$ over 5th--99th percentiles onto $[0, 1]$ and combine it with smoothed activity-pause transitions $\tilde{b}(t)$:
\begin{equation}
  s(t) = 0.6\,\tilde{p}(t) + 0.4\,\tilde{b}(t).
  \label{eq:pfa}
\end{equation}
Unlike raw loudness that fires on background transients, $s(t)$ emphasizes vocal pitch variation and turn transitions. Greedy non-maximum suppression targeting spacing $\max(2.0\,\text{s}, T/8)$ assigns higher resolution to $k = 4$ keyframes under a matched visual budget (median post/pre ratio $1.00$, Appendix~\ref{app:pfa}), reverting to uniform frames below $8\%$ voiced activity.

Uniting PFA and B-SPC yields one deterministic controller gated at $r = 1.0$ from initial uniform counts $(N_A, N_V)$:
\begin{itemize}
\item \textbf{Vision-Flooded ($r < 1.0$):} Run matched-budget CPU PFA and lock early-50\% B-SPC polarity on audio ($\mathcal{I}_{\min} = \mathcal{I}_A$).
\item \textbf{Audio-Flooded ($r \ge 1.0$):} Bypass PFA ($0$\,ms), keep uniform frames, and apply early-50\% B-SPC on vision ($\mathcal{I}_{\min} = \mathcal{I}_V$).
\end{itemize}
Locking polarity only (clamping to $0$ across $r = 1.0$) prevents inversion while keeping exact post-PFA parity.

\input{tables/tab1_main}

%% file: tables/tab1_main.tex
\begin{table*}[t]
  \centering
  \caption{Cross-architecture accuracy (\%) under one fixed controller ($r{=}1.0$, $\beta{=}1.0$, $\tau{=}3.0$, early-50\% global layers) across $6{,}291$ model--query runs ($2{,}097$ unique queries, $K{=}872$ videos; VMME-Long denotes Video-MME Long).}
  \label{tab:main}
  \footnotesize
  \setlength{\tabcolsep}{5.8pt}
  \begin{tabular}{@{}lcccccc@{}}
    \toprule
    \textbf{Model / Calibration Variant} & \textbf{Daily-Omni} & \textbf{Video-MME} & \textbf{VMME-Long} & \textbf{Pooled} & \textbf{$\Delta$ vs.\ Base} & \textbf{$p_{\mathrm{vid}}$} \\
    & ($N{=}1{,}197$) & ($N{=}900$) & ($N{=}300$) & ($N{=}2{,}097$) & (pp) & (Clustered) \\
    \midrule
    \multicolumn{7}{@{}l}{\textit{Qwen2.5-Omni-7B (Dense 28L; early-50\% global: L0--13)}} \\
    Base (Unmodified) & \NumQwenTwoDoBase & \NumQwenTwoVmBase & \NumQwenTwoVmlBase & \NumQwenTwoPoolBase & Ref. & Ref. \\
    B-SPC All-Global ($\beta{=}1.0$) & \underline{\NumQwenTwoDoBspcAll} & \NumQwenTwoVmBspcAll & \NumQwenTwoVmlBspcAll & \NumQwenTwoPoolBspcAll & \NumQwenTwoPoolBspcAllD & \NumQwenTwoPoolBspcAllP \\
    B-SPC Early-50\% ($\beta{=}1.0$) & \NumQwenTwoDoBspcEarly & \textbf{\NumQwenTwoVmBspcEarly} & \textbf{\NumQwenTwoVmlBspcEarly} & \underline{\NumQwenTwoPoolBspcEarly} & \underline{\NumQwenTwoPoolBspcEarlyD} & \NumQwenTwoPoolBspcEarlyP \\
    \rowcolor{ProTint}
    \textbf{ProCal-Omni (Single-Path)} & \textbf{\NumQwenTwoDoProcal} & \underline{\NumQwenTwoVmProcal} & \textbf{\NumQwenTwoVmlProcal} & \textbf{\NumQwenTwoPoolProcal} & \textbf{\NumQwenTwoPoolProcalD} & \textbf{\NumQwenTwoPoolProcalP} \\
    \midrule
    \multicolumn{7}{@{}l}{\textit{Gemma-4-12B-IT (Hybrid 40S+8G; early-50\% global: \{5,11,17,23\})}} \\
    Base (Unmodified) & \NumGemFourDoBase & \NumGemFourVmBase & \NumGemFourVmlBase & \NumGemFourPoolBase & Ref. & Ref. \\
    B-SPC All-Global ($\beta{=}1.0$) & \NumGemFourDoBspcAll & \NumGemFourVmBspcAll & \NumGemFourVmlBspcAll & \NumGemFourPoolBspcAll & \NumGemFourPoolBspcAllD & \NumGemFourPoolBspcAllP \\
    B-SPC Early-50\% ($\beta{=}1.0$) & \underline{\NumGemFourDoBspcEarly} & \textbf{\NumGemFourVmBspcEarly} & \textbf{\NumGemFourVmlBspcEarly} & \underline{\NumGemFourPoolBspcEarly} & \underline{\NumGemFourPoolBspcEarlyD} & \NumGemFourPoolBspcEarlyP \\
    \rowcolor{ProTint}
    \textbf{ProCal-Omni (Single-Path)} & \textbf{\NumGemFourDoProcal} & \underline{\NumGemFourVmProcal} & \textbf{\NumGemFourVmlProcal} & \textbf{\NumGemFourPoolProcal} & \textbf{\NumGemFourPoolProcalD} & \textbf{\NumGemFourPoolProcalP} \\
    \midrule
    \multicolumn{7}{@{}l}{\textit{Qwen3-Omni-30B-A3B (Sparse MoE 48L; early-50\% global: L0--23)}} \\
    Base (Unmodified) & \NumQwenThreeDoBase & \NumQwenThreeVmBase & \NumQwenThreeVmlBase & \NumQwenThreePoolBase & Ref. & Ref. \\
    B-SPC All-Global ($\beta{=}1.0$) & \NumQwenThreeDoBspcAll & \NumQwenThreeVmBspcAll & \NumQwenThreeVmlBspcAll & \NumQwenThreePoolBspcAll & \NumQwenThreePoolBspcAllD & \NumQwenThreePoolBspcAllP \\
    B-SPC Early-50\% ($\beta{=}1.0$) & \underline{\NumQwenThreeDoBspcEarly} & \underline{\NumQwenThreeVmBspcEarly} & \textbf{\NumQwenThreeVmlBspcEarly} & \underline{\NumQwenThreePoolBspcEarly} & \underline{\NumQwenThreePoolBspcEarlyD} & \NumQwenThreePoolBspcEarlyP \\
    \rowcolor{ProTint}
    \textbf{ProCal-Omni (Single-Path)} & \textbf{\NumQwenThreeDoProcal} & \textbf{\NumQwenThreeVmProcal} & \textbf{\NumQwenThreeVmlProcal} & \textbf{\NumQwenThreePoolProcal} & \textbf{\NumQwenThreePoolProcalD} & \textbf{\NumQwenThreePoolProcalP} \\
    \midrule
    \multicolumn{7}{@{}l}{\textit{Grand Three-Architecture Mean ($N=6{,}291$, clustered by $K=872$ unique videos)}} \\
    Base (Unmodified) & \NumGrandDoBase & \NumGrandVmBase & \NumGrandVmlBase & \NumGrandPoolBase & Ref. & Ref. \\
    B-SPC All-Global ($\beta{=}1.0$) & \NumGrandDoBspcAll & \NumGrandVmBspcAll & \NumGrandVmlBspcAll & \NumGrandPoolBspcAll & \NumGrandPoolBspcAllD & \NumGrandPoolBspcAllP \\
    PFA-Only ($r{<}1$ Frontend) & \underline{65.14} & 68.15 & 57.89 & \underline{66.43} & \underline{+1.11} & 0.0024 \\
    B-SPC Early-50\% ($\beta{=}1.0$) & \NumGrandDoBspcEarly & \underline{\NumGrandVmBspcEarly} & \textbf{\NumGrandVmlBspcEarly} & \NumGrandPoolBspcEarly & \NumGrandPoolBspcEarlyD & \NumGrandPoolBspcEarlyP \\
    \rowcolor{ProTint}
    \textbf{ProCal-Omni (Single-Path)} & \textbf{\NumGrandDoProcal} & \textbf{\NumGrandVmProcal} & \textbf{\NumGrandVmlProcal} & \textbf{\NumGrandPoolProcal} & \textbf{\NumGrandPoolProcalD} & \textbf{$<$0.0001} \\
    \bottomrule
  \end{tabular}
\end{table*}

%% file: sections/04_experiments.tex
\section{Experiments}
\label{sec:exp}

\subsection{Experimental Setup and Statistical Protocol}
\label{sec:setup}

We evaluate one fixed zero-tuning rule across Dense Qwen2.5-Omni-7B~\cite{qwen25omni}, Hybrid Gemma-4-12B-IT~\cite{gemma4}, and Sparse MoE Qwen3-Omni-30B-A3B~\cite{qwen3omni} under bfloat16 (BF16) greedy decoding on RTX A6000 GPUs, with both arms sharing native $600$--$660$\,s audio caps. Core evaluation spans $6{,}291$ model--query runs over $2{,}097$ unique queries and $K = 872$ videos across full Daily-Omni~\cite{dailyomni} and balanced Video-MME~\cite{videomme}, with matched short-clip budgets ($12{+}4$ on Qwen, $16{+}4$ on Gemma). Extended evaluation adds WorldSense~\cite{worldsense} and Video-Holmes~\cite{videoholmes}, totaling $7{,}102$ queries on Qwen2.5 and $3{,}508$ on stratified Gemma-4.

Statistical significance uses two-sided video-clustered paired bootstrap tests $p_{\mathrm{vid}}$ over $10{,}000$ resamples with 9-test Holm--Bonferroni correction (Table~\ref{tab:s1_stats}). Ledgers confirm $6{,}291/6{,}291$ gate matches. Pooled gains hold at $+1.79$\,pp without the $112$ shared videos and stay above $+2.01$\,pp across dual-PFA overlap and near-parity checks.

\subsection{Cross-Architecture Efficacy and Controlled Attribution}
\label{sec:main_results}

\begin{figure*}[t]
  \centering
  \includegraphics[width=\textwidth]{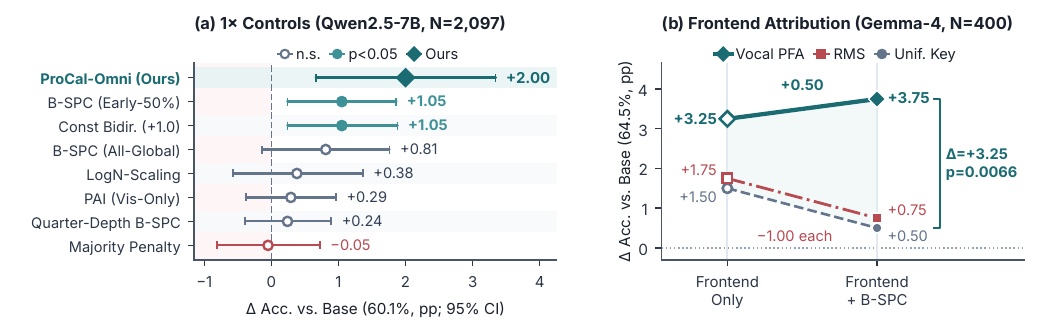}
  \caption{Controlled single-pass comparisons. (a) Matched-budget $1\times$ controls with 95\% CIs on Qwen2.5-Omni-7B ($N = 2{,}097$), incl.\ fixed `Const Bidir.'. (b) Gemma-4-12B frontend attribution ($N = 400$; hollow: frontend only, filled: $+$B-SPC).}
  \label{fig:baselines}
\end{figure*}

One fixed parity rule at $r = 1.0$ lifts pooled accuracy by \NumGrandPoolProcalD\,pp across Dense, Hybrid, and Sparse MoE backbones ($p_{\mathrm{vid}} < 0.0001$, Table~\ref{tab:main}). Gains pass Holm correction on Dense and Hybrid and stay positive on MoE (Table~\ref{tab:s1_stats}). Comparing architectures reveals how native tokenization shapes each regime. Denser $25$\,Hz streams in Qwen2.5-Omni-7B and Gemma-4-12B face stronger visual starvation on long videos and drive the largest lifts on Video-MME Long, whereas sparser $13$\,Hz Qwen3-Omni-30B triggers short-clip audio recovery more often. Across $6{,}291$ runs, PFA-only adds $+1.11$\,pp with zero shift on Video-MME, while early-50\% B-SPC adds $+1.05$\,pp and drives Video-MME gains. Early-50\% calibration also beats all-global by \NumGrandEarlyVsAllBspcD\,pp ($p_{\mathrm{vid}} = \NumGrandEarlyVsAllBspcP$), showing that perturbing deeper layers erodes early gains. On Daily-Omni, gains focus on Event Sequence, Context Understanding, and AV Alignment while Reasoning stays flat (Table~\ref{tab:s8_tasks}).

\begin{figure*}[t]
  \centering
  \includegraphics[width=\textwidth]{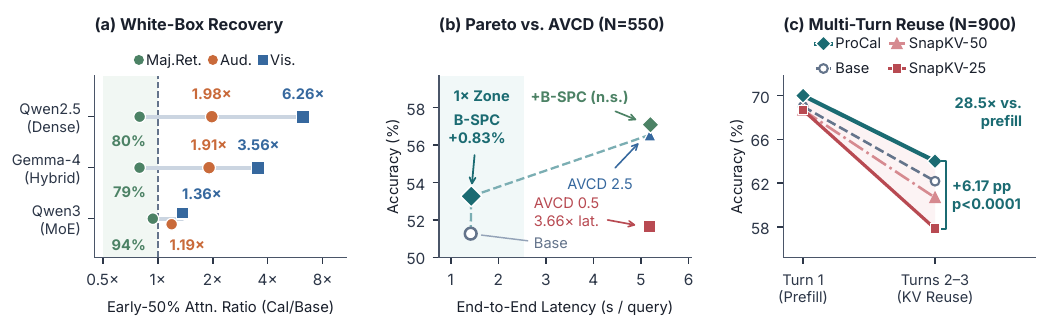}
  \caption{Mechanism, Pareto trade-off, and shared-prefix KV reuse. (a) Early-50\% attention ratios (`Maj.Ret.': min.\ majority retention; Qwen3 $n{=}5$ for $r{<}1$, Table~\ref{tab:s4_whitebox}). (b) B-SPC vs.\ 4-pass AVCD ($3.66\times$ latency, $N = 550$). (c) Shared-prefix reuse vs.\ SnapKV eviction ($N = 900$).}
  \label{fig:mech_pareto}
\end{figure*}

Under an identical $1\times$ budget on Qwen2.5-Omni-7B, Fig.~\ref{fig:baselines}(a) compares B-SPC against competing single-pass controls. Majority Penalty slightly hurts accuracy because suppressing dominant keys diverts freed mass into $\mathcal{I}_O$, confirming Proposition~\ref{prop:bspc}. Unidirectional PAI~\cite{pai} and uniform LogN-Scaling~\cite{logn} stall near baseline: PAI aggravates short-clip audio starvation, whereas LogN rescales both modalities equally without changing their ratio. On visual-starved Video-MME ($r \ge 1$), adaptive B-SPC adds $+1.26$\,pp, outperforming both PAI ($+0.38$\,pp) and fixed `Const Bidir.\ $+1.0$' ($+0.38$\,pp). Although `Const' ties B-SPC overall at $+1.05$\,pp via short clips, $|\mathrm{clip}(\log r, \pm 3)|$ avoids amplitude tuning and vanishes cleanly near parity (Table~\ref{tab:s7_gemma4_ext}). Five-fold nested CV over $\beta$ stays within \NumNestedCvGap\,pp of fixed $\beta = 1.0$ (Fig.~\ref{fig:s1_robust}(a)).

Figure~\ref{fig:baselines}(b) compares short-clip keyframe placement under a matched visual budget on Gemma-4-12B. Uniform and root-mean-square (RMS) loudness keyframes regress once paired with B-SPC, because loudness triggers often fire on background transients rather than speech cues. Amplifying audio attention on mismatched frames introduces cross-modal interference. In contrast, Vocal PFA places high-resolution frames on vocal emphasis and turn transitions, preserving its lift under B-SPC to beat uniform keyframes by \NumGemAttrVsUnifD\,pp ($p_{\mathrm{vid}} = \NumGemAttrVsUnifP$). On Video-Holmes ($N = 1{,}629$), pure-CPU vocal grounding beats RMS by $+10.44$\,pp in Hit@3 ($p_{\mathrm{vid}} = 0.0088$, Table~\ref{tab:s8_tasks}), though frontend margins vary across backbones.

\subsection{White-Box Mechanism, Pareto Frontier, and Shared-Prefix Reuse}
\label{sec:mechanism}

White-box attention probes across all three families confirm directional recovery behind Table~\ref{tab:main} (Fig.~\ref{fig:mech_pareto}(a), Table~\ref{tab:s4_whitebox}). Early-50\% calibration amplifies starved audio by $1.19$--$1.98\times$ on short clips. On long videos, it amplifies starved vision by $1.36$--$6.26\times$. Majority retention holds at $79$--$90\%$ on Dense/Hybrid and $94\%$ on MoE, slightly below single-layer Proposition~\ref{prop:bspc} bounds due to multi-layer residual coupling. Disjoint $30$-video Qwen3 probes isolate layer quartiles: calibrated Q1--Q2 elevate minority mass, while uncalibrated Q3--Q4 hold $0.98$--$1.00\times$ mean ratios near baseline.

Comparing single-pass calibration against 4-pass AVCD~\cite{avcd} on Qwen2.5-Omni-7B exposes a clear speed--accuracy trade-off (Fig.~\ref{fig:mech_pareto}(b), Table~\ref{tab:s2_boundary_avcd}). At $+0.83\%$ latency overhead, single-pass B-SPC beats \NumAvcdSlowdownVsBase$\times$-slower $\alpha = 0.5$ AVCD. High-strength $\alpha = 2.5$ AVCD trades four passes for higher accuracy, while stacking B-SPC adds no significant lift ($p_{\mathrm{vid}} = \NumAvcdStackMargP$). B-SPC therefore occupies the practical $1\times$ low-latency Pareto point.

Shared-prefix multi-query reuse directly separates zero-eviction calibration from KV pruning across $900$ independent sequential questions on $300$ Video-MME videos (Fig.~\ref{fig:mech_pareto}(c), Table~\ref{tab:s6_multiturn}). Reusing the cached Turn-1 prefix cuts follow-up latency by \NumMtReuseSpeedup$\times$, matching unmodified Base reuse ($29.3\times$). On Turn~1, SnapKV~\cite{snapkv} appears benign because eviction aligns with the opening query, yet on unseen follow-ups permanent pruning erases latent evidence and degrades accuracy sharply. Leaving prefix KV intact, ProCal-Omni beats full-KV Base by \NumMtProcalAllD\,pp overall ($p_{\mathrm{vid}} = \NumMtProcalAllP$) and beats SnapKV-50\% across all turns (\NumMtProcalVsSkFiftyAllD\,pp). On unseen follow-ups, it widens its lead over SnapKV-25\% to \NumMtProcalVsSkTwentyFiveFuD\,pp ($p_{\mathrm{vid}} < 0.0001$).

\input{tables/tab2_hardware}

\subsection{Cross-Architecture Boundaries and Open-Ended Fluency}
\label{sec:boundaries}

Extending evaluation to $3{,}168$ valid WorldSense clips and Video-Holmes maps where calibration helps and where it stays neutral (Tables~\ref{tab:s2_boundary_avcd} and~\ref{tab:s7_gemma4_ext}). On Qwen2.5-Omni-7B ($N = 7{,}102$), natural four-benchmark gain moderates to \NumFourBenchD\,pp because balanced ratios dominate WorldSense and text-heavy Video-Holmes leaves little modality skew, while starved tails still gain (Fig.~\ref{fig:s1_robust}(b)). On stratified Gemma-4-12B, four-benchmark accuracy rises \NumGemFourBenchD\,pp ($p_{\mathrm{vid}} = \NumGemFourBenchP$), with IPW WorldSense at $+1.67$\,pp. High-ratio gains peak at $r \ge 4$ (\NumGemWsLongD\,pp) and persist at $+6.90$\,pp on the $90\%$ uncapped clips, while Video-Holmes stays neutral. WorldSense tasks expose one clear trade-off: Event Recognition and Audio Source Localization improve, whereas fixed-grid Temporal Localization drops ($-4.17$\,pp) as non-uniform PFA spacing shifts uniform time grids.

Open-ended $48$-token greedy generation across $680$ queries verifies that early-layer calibration preserves output fluency with negligible 4-gram repetition (Table~\ref{tab:s3_openended}). Qwen2.5 improves Video-MME and hallucination scores while staying flat on Daily-Omni. On Gemma-4, hallucination trends positively and Video-MME invalid repetition loops drop from $44$ to $13$, while mutually valid pairs match baseline exactly ($64/102$), confirming clean loop suppression rather than answer drift.

\subsection{Hardware Latency and Fused Triton Decode Ledger}
\label{sec:hardware}

Table~\ref{tab:hardware} audits single-request RTX A6000 BF16 latency from $30$\,s to $30$\,min under matched visual caps and native audio windows, isolating CPU preprocessing from GPU prefill and 32-token decoding. Prefix-Split SDPA holds GPU prefill overhead below $1.1\%$ across durations on both backbones with $+0.00$\,GB persistent KV VRAM because prefix queries remain on native FlashAttention-2. At $L = 32\text{k}$, transient concatenation workspace adds $+224$\,MiB, whereas FlexAttention~\cite{flexattn} adds \NumFlexDeltaMb\,MiB (Table~\ref{tab:s5_kernel}). Serial CPU PFA runs only on short clips ($185$\,ms at $30$\,s, including $109$\,ms audio decode) and adds $0$\,ms once $r \ge 1$.

Autoregressive decoding highlights a clear contrast between hybrid and dense backbones. Because Hybrid Gemma-4-12B modifies only four global layers, standard decoding stays lightweight without custom kernels. On dense Qwen2.5-Omni-7B, however, applying explicit masks across 14 calibrated layers disables fused attention and slows decoding by up to \NumEagerDecPctMax\%. Our zero-mask GQA Triton FlashDecode kernel removes this penalty by injecting the cached 1D bias in registers using a reusable $0.46$\,MB split-K buffer. It holds decode overhead to $2.3$--$5.5\%$ up to $10$\,min and \NumTritonDecPctE\% at $30$\,min. Greedy decoding reaches $32/32$ agreement and runs \NumTritonKernSpeedup$\times$ faster than explicit masking at $L = 32\text{k}$ (Table~\ref{tab:s5_kernel}). Leaving prefix KV untouched, multi-query reuse keeps the exact baseline KV footprint.

%% file: tables/tab2_hardware.tex
\begin{table*}[t]
  \centering
  \caption{NVIDIA RTX A6000 (BF16, $\text{batch}{=}1$) GPU prefill/decode latency and overhead ($\Delta\%$) under $600$--$660$\,s audio caps ($5$-repeat prefill, $3$-repeat $32$-token decode; CPU PFA at $30$\,s includes $109$\,ms decode, separate from GPU $\Delta\%$; Qwen2.5 uses Triton).}
  \label{tab:hardware}
  \footnotesize
  \setlength{\tabcolsep}{5.8pt}
  \begin{tabular}{@{}lccccc@{}}
    \toprule
    \textbf{Clip} & \textbf{CPU PFA} & \textbf{Qwen2.5 Prefill} & \textbf{Qwen2.5 Fused Decode} & \textbf{Gemma-4 Prefill} & \textbf{Gemma-4 Decode} \\
    \textbf{Dur.} & ($r{<}1$ only) & (ms, $\Delta\%$ vs.\ Base) & (ms/tok, $\Delta\%$ vs.\ Base) & (ms, $\Delta\%$ vs.\ Base) & (ms/tok, $\Delta\%$ vs.\ Base) \\
    \midrule
    30\,s & \NumCpuPfaThirtyMs\,ms & \NumQPreCalA$_{\pm\NumQPreCalStdA}$ (\NumQPrePctA\%) & \NumTritonDecA$_{\pm\NumTritonDecStdA}$ (\NumTritonDecPctA\%) & \NumGPreCalA$_{\pm\NumGPreCalStdA}$ (\NumGPrePctA\%) & \NumGDecCalA$_{\pm\NumGDecCalStdA}$ (\NumGDecPctA\%) \\
    2\,min & 0\,ms & \NumQPreCalB$_{\pm\NumQPreCalStdB}$ (\NumQPrePctB\%) & \NumTritonDecB$_{\pm\NumTritonDecStdB}$ (\NumTritonDecPctB\%) & \NumGPreCalB$_{\pm\NumGPreCalStdB}$ (\NumGPrePctB\%) & \NumGDecCalB$_{\pm\NumGDecCalStdB}$ (\NumGDecPctB\%) \\
    5\,min & 0\,ms & \NumQPreCalC$_{\pm\NumQPreCalStdC}$ (\NumQPrePctC\%) & \NumTritonDecC$_{\pm\NumTritonDecStdC}$ (\NumTritonDecPctC\%) & \NumGPreCalC$_{\pm\NumGPreCalStdC}$ (\NumGPrePctC\%) & \NumGDecCalC$_{\pm\NumGDecCalStdC}$ (\NumGDecPctC\%) \\
    10\,min & 0\,ms & \NumQPreCalD$_{\pm\NumQPreCalStdD}$ (\NumQPrePctD\%) & \NumTritonDecD$_{\pm\NumTritonDecStdD}$ (\NumTritonDecPctD\%) & \NumGPreCalD$_{\pm\NumGPreCalStdD}$ (\NumGPrePctD\%) & \NumGDecCalD$_{\pm\NumGDecCalStdD}$ (\NumGDecPctD\%) \\
    30\,min & 0\,ms & \NumQPreCalE$_{\pm\NumQPreCalStdE}$ (\NumQPrePctE\%) & \NumTritonDecE$_{\pm\NumTritonDecStdE}$ (\NumTritonDecPctEOne\%) & \NumGPreCalE$_{\pm\NumGPreCalStdE}$ (\NumGPrePctE\%) & \NumGDecCalE$_{\pm\NumGDecCalStdE}$ (\NumGDecPctE\%) \\
    \bottomrule
  \end{tabular}
\end{table*}

%% file: sections/05_conclusion.tex
\section{Conclusion}
\label{sec:conclusion}

Reliable audio-visual inference in Omni-LLMs cannot assume a static dominant modality. Rather than evicting KV caches or repeating costly forward passes, our findings establish a decoupled inference principle. Duration-driven modality skew enters early global layers as a structural softmax partition bias that parity-anchored calibration mitigates while leaving deeper layers uncalibrated and prefix KV intact. Pairing early-50\% B-SPC with matched-budget acoustic frame allocation yields one zero-tuning controller across dense, hybrid, and sparse MoE decoders.

Zero-eviction calibration also preserves shared-prefix multi-query KV reuse against eviction loss while staying neutral on balanced workloads. Future work will condition keyframe placement on query intent to protect fixed-grid temporal localization, extend fused calibration to batched decoding, and scale to hour-long continuous streaming. More broadly, as omnimodal systems move toward persistent real-world interaction, resolving structural modality starvation at inference time offers a lightweight, foundational complement to model scaling and retraining.

%% file: sections/06_appendix.tex
\appendix

\noindent\textbf{Overview.} Appendix~\ref{app:theory} summarizes notation (Table~\ref{tab:s0_notation}), proves Proposition~\ref{prop:bspc} with a Majority-Penalty contrast, and details the Paralinguistic Frame Allocator (PFA) protocol. Appendix~\ref{app:results} provides hyperparameter robustness (Fig.~\ref{fig:s1_robust}) along with complete statistical, boundary, open-ended, white-box, kernel, KV-reuse, and task ledgers (Tables~\ref{tab:s1_stats}--\ref{tab:s8_tasks}).

\section{Notation, Proof of Proposition~\ref{prop:bspc}, and PFA Details}
\label{app:theory}

\begin{table*}[t]
  \centering
  \caption{Notation at a glance across all main and appendix sections.}
  \label{tab:s0_notation}
  \footnotesize
  \setlength{\tabcolsep}{5.0pt}
  \begin{tabular}{@{}lll@{}}
    \toprule
    \textbf{Symbol} & \textbf{Domain} & \textbf{Physical and Mathematical Meaning} \\
    \midrule
    $N_A, N_V$ & $\mathbb{Z}_{>0}$ & Audio and visual token counts in the prompt sequence \\
    $r, r_{\mathrm{init}}$ & $\mathbb{R}_{>0}$ & Ratio $r = N_A / N_V$ and initial uniform-grid ratio locking gate polarity at $r = 1.0$ \\
    $\mathcal{I}_A, \mathcal{I}_V, \mathcal{I}_{\min}$ & $\subset \{0,\dots,L{-}1\}$ & Index sets of audio, visual, and calibrated minority modality keys \\
    $\Delta_{\mathrm{cal}}$ & $[0, \beta\tau]$ & Closed-form minority logit shift $\beta|\mathrm{clip}(\log r, -\tau, \tau)|$ ($\beta=1.0, \tau=3.0$) \\
    $\mathcal{G}_{\mathrm{early}}$ & $\subset \{0,\dots,N_L{-}1\}$ & Initial $50\%$ of global full-attention layers (L0--13, \{5,11,17,23\}, L0--23) \\
    $q_{\mathrm{start}}, L_q, L$ & $\mathbb{Z}_{\ge 0}, \mathbb{Z}_{>0}$ & Query-start index ($0$ on cached follow-up), tail length $L_q = L - q_{\mathrm{start}}$, total length \\
    $Z_A, Z_V, Z_O$ & $\mathbb{R}_{\ge 0}$ & Unnormalized exponential attention partition sums for audio, visual, and other tokens \\
    $s(t)$ & $[0, 1]$ & Pure-CPU paralinguistic score $0.6\,\tilde{p}(t) + 0.4\,\tilde{b}(t)$ over $0.5$\,s bins \\
    $p_{\mathrm{vid}}, p_{\mathrm{Holm}}$ & $[0, 1]$ & Video-clustered paired bootstrap $p$-value ($10{,}000$ resamples, seed~42) and Holm $p$-value \\
    \bottomrule
  \end{tabular}
\end{table*}

\subsection{Complete Proof of Proposition~\ref{prop:bspc} (Single-Layer Softmax)}
\label{app:proof}
{\setlength{\abovedisplayskip}{4pt plus 1pt minus 1pt}
\setlength{\belowdisplayskip}{4pt plus 1pt minus 1pt}
\begin{proof}
Consider a single attention head and fixed query $q$ with fixed uncalibrated pre-softmax logits $s_j = q^\top k_j / \sqrt{d}$ for $j \in \{0,\dots,L-1\}$. Define modality partition sums $Z_{\min} = \sum_{j \in \mathcal{I}_{\min}} e^{s_j}$, $Z_{\mathrm{maj}} = \sum_{j \in \mathcal{I}_{\mathrm{maj}}} e^{s_j}$, and $Z_O = \sum_{j \in \mathcal{I}_O} e^{s_j}$, with total partition $Z = Z_{\min} + Z_{\mathrm{maj}} + Z_O$ and uncalibrated masses $M_{\min} = Z_{\min} / Z$, $M_{\mathrm{maj}} = Z_{\mathrm{maj}} / Z$.

Under B-SPC, every key $j \in \mathcal{I}_{\min}$ receives the identical scalar shift $+\Delta_{\mathrm{cal}} \ge 0$, while all keys in $\mathcal{I}_{\mathrm{maj}} \cup \mathcal{I}_O$ remain untouched. Therefore,
\begin{align}
  \tilde{Z}_{\min} &= \sum_{j \in \mathcal{I}_{\min}} e^{s_j + \Delta_{\mathrm{cal}}} = e^{\Delta_{\mathrm{cal}}} Z_{\min}, \label{eq:s_zmin} \\
  \begin{split}
    \tilde{Z} &= e^{\Delta_{\mathrm{cal}}} Z_{\min} + Z_{\mathrm{maj}} + Z_O \\
              &= Z\bigl[1 + (e^{\Delta_{\mathrm{cal}}} - 1) M_{\min}\bigr].
  \end{split} \label{eq:s_ztot}
\end{align}
Dividing $\tilde{Z}_{\min}$ and $Z_{\mathrm{maj}}$ by $\tilde{Z}$ directly yields
\begin{equation}
  \begin{aligned}
    \tilde{M}_{\min} &= \frac{e^{\Delta_{\mathrm{cal}}} M_{\min}}{1 + (e^{\Delta_{\mathrm{cal}}} - 1) M_{\min}}, \\
    \frac{\tilde{M}_{\mathrm{maj}}}{M_{\mathrm{maj}}} &= \frac{1}{1 + (e^{\Delta_{\mathrm{cal}}} - 1) M_{\min}}.
  \end{aligned}
  \label{eq:s_masses}
\end{equation}
Differentiating $\tilde{M}_{\min}$ with respect to $\Delta_{\mathrm{cal}}$ gives, for every $M_{\min} \in (0, 1)$,
\begin{equation}
  \frac{\partial \tilde{M}_{\min}}{\partial \Delta_{\mathrm{cal}}}
  = \frac{e^{\Delta_{\mathrm{cal}}} M_{\min} (1 - M_{\min})}{\bigl[1 + (e^{\Delta_{\mathrm{cal}}} - 1) M_{\min}\bigr]^2} > 0,
  \label{eq:s_mono}
\end{equation}
establishing strict monotonicity. Whenever $\beta = 1.0$ and $|\log r| \le \tau$, we have $e^{\Delta_{\mathrm{cal}}} = \max(r, r^{-1}) = N_{\mathrm{maj}} / N_{\min}$, so
\begin{equation}
  \frac{\tilde{Z}_{\min}}{\tilde{Z}_{\mathrm{maj}}}
  = \frac{N_{\mathrm{maj}}}{N_{\min}} \cdot \frac{N_{\min} \bar{\phi}_{\min}}{N_{\mathrm{maj}} \bar{\phi}_{\mathrm{maj}}}
  = \frac{\bar{\phi}_{\min}}{\bar{\phi}_{\mathrm{maj}}},
  \label{eq:s_parity}
\end{equation}
achieving exact single-layer cardinality-invariant parity between audio and visual modalities. Finally, for any two keys $u, v \in \mathcal{I}_{\mathrm{maj}} \cup \mathcal{I}_O$, $\tilde{a}_u / \tilde{a}_v = (e^{s_u}/\tilde{Z}) / (e^{s_v}/\tilde{Z}) = e^{s_u - s_v} = a_u / a_v$, so relative ranking among all uncalibrated keys is preserved (as is ranking within $\mathcal{I}_{\min}$).

\noindent\textbf{Contrast with Majority Penalty.} Subtracting $\Delta_{\mathrm{cal}}$ from $\mathcal{I}_{\mathrm{maj}}$ yields the same $A{:}V$ ratio $\tilde{Z}_{\min}/\tilde{Z}_{\mathrm{maj}} = e^{\Delta_{\mathrm{cal}}} Z_{\min}/Z_{\mathrm{maj}}$, yet scales minority mass only by
\begin{equation}
  \frac{\tilde{M}_{\min}^{\mathrm{pen}}}{M_{\min}} = \frac{1}{1 - (1 - e^{-\Delta_{\mathrm{cal}}}) M_{\mathrm{maj}}}.
  \label{eq:s_majpen}
\end{equation}
Because text and sink tokens dominate early layers ($M_O \gg M_{\mathrm{maj}}$), penalizing $\mathcal{I}_{\mathrm{maj}}$ diverts freed mass mostly into $\mathcal{I}_O$ rather than $\mathcal{I}_{\min}$. It also perturbs dominant cues relative to $\mathcal{I}_O$, matching the $-0.05$\,pp Majority Penalty control in Fig.~\ref{fig:baselines}(a). Proposition~\ref{prop:bspc} assumes fixed single-layer logits. Across $14$--$24$ cascaded layers, residual coupling and spiky attention lower empirical retention below this bound (Table~\ref{tab:s4_whitebox}).
\end{proof}}

\subsection{Dual-Resolution PFA Coverage Intuition and Protocol Details}
\label{app:pfa}
PFA selects $k = 4$ high-resolution keyframes deterministically via greedy non-maximum suppression (NMS) over $s(t)$ and pairs them with coarse uniform frames. It is a deterministic budget allocator rather than an i.i.d.\ importance sampler. Coarse uniform frames preserve baseline coverage across $[0, T]$, while placing $k$ high-resolution frames at peaks of $s(t)$ with target spacing $\max(2.0\,\text{s}, T/(2k))$ improves Hit@$k$ when visual events align with vocal cues (Table~\ref{tab:s8_tasks}). Fixed-grid temporal localization conversely favors uniform frame spacing.

\smallskip\noindent\textbf{Audio Windows and Acoustic Features.} Both arms truncate audio identically from clip onset at native model limits. Qwen2.5-Omni-7B caps $25$\,Hz audio at $660$\,s, or $16{,}500$ tokens. Gemma-4-12B caps $25$\,Hz audio at $600$\,s, or $15{,}000$ tokens. Qwen3-Omni-30B caps $13$\,Hz audio at $660$\,s, or $8{,}580$ tokens. For $r < 1$, YIN searches $75$--$450$\,Hz and gates voiced frames to $80$--$440$\,Hz above 40th-percentile energy. Pause detection uses a 35th-percentile energy floor. Each $0.5$\,s bin pools $0.6\max + 0.4\mathrm{mean}$ over clip-median $f_0$. Features undergo 5th--99th percentile normalization per channel and once more after combining $0.6\tilde{p} + 0.4\tilde{b}$.

\smallskip\noindent\textbf{Fallbacks and Matched Budgets.} The $<8\%$ voiced-activity threshold acts as a silent-clip fallback reverting to uniform timestamps ($4/2{,}097$ core queries). Below $8$\,s, NMS relaxes spacing by $0.5\times$ and backfills unique uniform timestamps. Coarse plus hi-res layouts match uniform token budgets. Qwen2.5 pairs $12+4$ frames capped at $200{,}704$\,px using $28{\times}28$ patches against $16$ uniform frames. Qwen3 pairs $12+4$ frames capped at $262{,}144$\,px using $32{\times}32$ patches. Gemma-4 pairs $16+4$ frames capped at $768$\,px max side against $32$ uniform frames. Across $4{,}121$ core PFA runs, $r_{\mathrm{post}}/r_{\mathrm{init}}$ has median $1.0000$ with 5th--95th interval $[0.911, 1.047]$.

\begin{figure*}[t]
  \centering
  \includegraphics[width=0.84\textwidth]{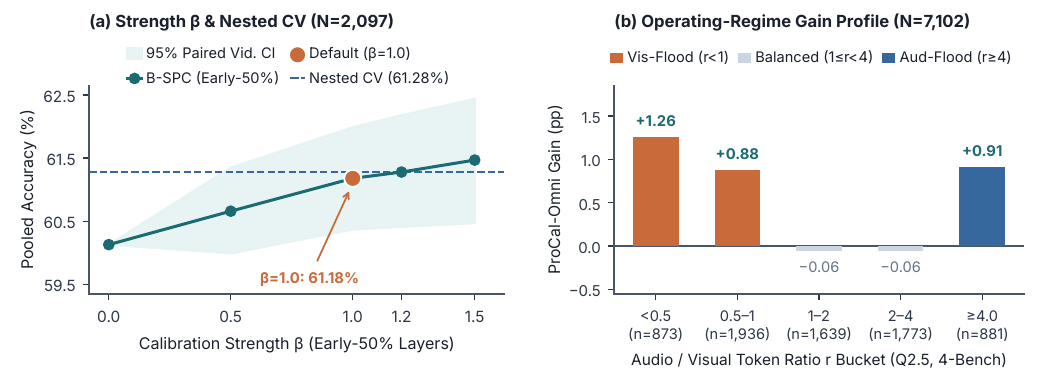}
  \caption{Hyperparameter robustness and operating regimes on Qwen2.5-Omni-7B. (a) Calibration strength $\beta$ sweep with 95\% video-clustered CIs and 5-fold nested cross-validation ($N = 2{,}097$). (b) Four-benchmark accuracy gain across five token-ratio $r$ buckets ($N = 7{,}102$).}
  \label{fig:s1_robust}
\end{figure*}

\smallskip\noindent\textbf{Caching, Gate Locking, and Inference Scope.} Our \texttt{pfa.py} implementation scopes acoustic saliency cache keys by dataset tag and file size. Excluding all $112$ cross-benchmark shared videos preserves $+1.79$\,pp ($N{=}4{,}647$), and excluding shared videos with dual-benchmark PFA activation yields $+2.05$\,pp ($N{=}6{,}042$, Table~\ref{tab:s1_stats}). The controller locks gate polarity at $r=1.0$ via \texttt{lock\_gate\_direction=True}. It clamps shifts to $0$ if patch rounding crosses unity while computing exact post-PFA parity magnitudes, and excluding the $9$ near-parity clips preserves $+2.01$\,pp (Table~\ref{tab:s1_stats}). WorldSense evaluates $3{,}168/3{,}172$ valid clips after excluding 4 corrupt files. All bootstrap tests use \texttt{PCG64(seed=42)} over sorted \texttt{video\_id} clusters and $10{,}000$ resamples, with minimum two-sided step $0.0002$. An exact cluster sign-flip test confirms Grand Mean $p = 1.98 \times 10^{-6}$. The implementation targets $\text{batch}=1$, PyTorch SDPA, and Triton $D \in \{64, 128, 256\}$.

\section{Extended Statistical Ledgers}
\label{app:results}

\subsection{Hyperparameter Robustness, Primary Ledgers, and Boundaries}
Figure~\ref{fig:s1_robust} charts calibration-strength stability and operating-regime gains on Qwen2.5-Omni-7B. Across $\beta \in [0.5, 1.5]$, pooled accuracy stays near its $\beta = 1.0$ parity anchor, and 5-fold nested cross-validation tracks fixed $\beta = 1.0$ within \NumNestedCvGap\,pp. Across all $7{,}102$ four-benchmark queries, gains concentrate in both starved tails ($r < 1$ and $r \ge 4$) while middle ratios near parity ($1 \le r < 4$) stay neutral.

Table~\ref{tab:s1_stats} reports the full 9-test Holm--Bonferroni statistical ledger for Table~\ref{tab:main} ($N = 6{,}291$, $K = 872$ videos) together with 3-architecture component ablations (PFA-Only and B-SPC Early-50\%) and three sensitivity exclusions covering cross-benchmark shared videos, dual-PFA overlaps, and near-parity clips. Table~\ref{tab:s2_boundary_avcd} expands the four-benchmark boundary ledger on Qwen2.5-Omni-7B alongside the matched $N = 550$ speed--accuracy comparison against 4-pass AVCD. Table~\ref{tab:s3_openended} audits 48-token open-ended greedy generation across $680$ queries, verifying low 4-gram repetition and clean loop reduction on Gemma-4 Video-MME.

\subsection{White-Box Probes, Kernel Audits, KV Reuse, and Task Attribution}
Table~\ref{tab:s4_whitebox} details early-50\% white-box attention masses across all three architectures plus disjoint 30-video layer quartiles on Qwen3-Omni-30B-A3B, separating calibrated early layers (Q1--Q2) from uncalibrated deep layers (Q3--Q4). Table~\ref{tab:s5_kernel} isolates RTX A6000 BF16 prefill and single-token GQA decode kernels from $L = 2\text{k}$ to $32\text{k}$, contrasting Prefix-Split SDPA, FlexAttention, explicit masking, and our zero-mask Triton FlashDecode kernel.

Table~\ref{tab:s6_multiturn} evaluates shared-prefix multi-query KV reuse on Video-MME-900 ($300 \times 3$ independent sequential questions) against SnapKV-50\% and SnapKV-25\% eviction. Table~\ref{tab:s7_gemma4_ext} reports the stratified four-benchmark boundary ledger on Gemma-4-12B-IT across five token-ratio buckets, including the fixed-shift `Const' control and IPW reweighting to natural WorldSense shares. Finally, Table~\ref{tab:s8_tasks} provides fine-grained task breakdowns on Daily-Omni (3-architecture pooled) and WorldSense (Qwen2.5-7B), together with pure-CPU keyframe grounding Hit@3 on Video-Holmes ($N = 1{,}629$).

\begin{table*}[t]
  \centering
  \caption{Complete 9-test primary statistical ledger for Table~\ref{tab:main} across $6{,}291$ runs, $2{,}097$ queries, and $K = 872$ videos ($10{,}000$-resample bootstrap, \texttt{PCG64(seed=42)}). PFA \% gives the pooled trigger rate. Bottom rows report 3-architecture ablations and sensitivity exclusions.}
  \label{tab:s1_stats}
  \footnotesize
  \setlength{\tabcolsep}{4.0pt}
  \begin{tabular}{@{}lccccccc@{}}
    \toprule
    \textbf{Architecture / Benchmark Split} & \textbf{Base} & \textbf{ProCal} & \textbf{$\Delta$ (pp)} & \textbf{95\% Vid. CI} & \textbf{$p_{\mathrm{vid}}$} & \textbf{$p_{\mathrm{Holm}}$} & \textbf{W / L} \\
    \midrule
    Qwen2.5-7B (25\,Hz, PFA \NumQwenTwoPfaRate\%): Daily-Omni & \NumQwenTwoDoBase & \NumQwenTwoDoProcal & \NumQwenTwoDoProcalD & [+0.58, +4.72] & 0.0128 & 0.0768 & 96 / 64 \\
    \quad Qwen2.5-7B: Video-MME ($N{=}900$) & \NumQwenTwoVmBase & \NumQwenTwoVmProcal & +1.11 & [-0.33, +2.67] & 0.1672 & 0.4164 & 28 / 18 \\
    \quad \textbf{Qwen2.5-7B: Pooled ($N{=}2{,}097$)} & \textbf{\NumQwenTwoPoolBase} & \textbf{\NumQwenTwoPoolProcal} & \textbf{\NumQwenTwoPoolProcalD} & \textbf{[\NumQwenTwoPoolProcalCiLo, \NumQwenTwoPoolProcalCiHi]} & \textbf{\NumQwenTwoPoolProcalP} & \textbf{\NumQwenTwoHolmP} & \textbf{124 / 82} \\
    \midrule
    Gemma-4-12B (25\,Hz, PFA \NumGemFourPfaRate\%): Daily-Omni & \NumGemFourDoBase & \NumGemFourDoProcal & \NumGemFourDoProcalD & [+1.34, +5.22] & 0.0012 & 0.0096 & 89 / 50 \\
    \quad Gemma-4-12B: Video-MME ($N{=}900$) & \NumGemFourVmBase & \NumGemFourVmProcal & +1.78 & [-0.45, +4.00] & 0.1388 & 0.4164 & 62 / 46 \\
    \quad \textbf{Gemma-4-12B: Pooled ($N{=}2{,}097$)} & \textbf{\NumGemFourPoolBase} & \textbf{\NumGemFourPoolProcal} & \textbf{\NumGemFourPoolProcalD} & \textbf{[\NumGemFourPoolProcalCiLo, \NumGemFourPoolProcalCiHi]} & \textbf{\NumGemFourPoolProcalP} & \textbf{\NumGemFourHolmP} & \textbf{151 / 96} \\
    \midrule
    Qwen3-30B (13\,Hz, PFA \NumQwenThreePfaRate\%): Daily-Omni & \NumQwenThreeDoBase & \NumQwenThreeDoProcal & \NumQwenThreeDoProcalD & [-0.16, +3.66] & 0.0816 & 0.3264 & 81 / 60 \\
    \quad Qwen3-30B: Video-MME ($N{=}900$) & \NumQwenThreeVmBase & \NumQwenThreeVmProcal & +1.00 & [-0.67, +2.67] & 0.2550 & 0.4164 & 35 / 26 \\
    \quad \textbf{Qwen3-30B: Pooled ($N{=}2{,}097$)} & \textbf{\NumQwenThreePoolBase} & \textbf{\NumQwenThreePoolProcal} & \textbf{\NumQwenThreePoolProcalD} & \textbf{[\NumQwenThreePoolProcalCiLo, \NumQwenThreePoolProcalCiHi]} & \textbf{\NumQwenThreePoolProcalP} & \textbf{\NumQwenThreeHolmP} & \textbf{116 / 86} \\
    \midrule
    \rowcolor{ProTint}
    \textbf{Grand 3-Arch Mean ($N{=}6{,}291$, $K{=}872$)} & \textbf{\NumGrandPoolBase} & \textbf{\NumGrandPoolProcal} & \textbf{\NumGrandPoolProcalD} & \textbf{[\NumGrandPoolProcalCiLo, \NumGrandPoolProcalCiHi]} & \textbf{$<$0.0001} & \textbf{--} & \textbf{391 / 264} \\
    Grand 3-Arch PFA-Only ($N{=}6{,}291$) & 65.32 & 66.43 & +1.11 & [+0.41, +1.81] & 0.0024 & -- & 284 / 214 \\
    Grand 3-Arch B-SPC Early-50\% ($N{=}6{,}291$) & 65.32 & 66.36 & +1.05 & [+0.48, +1.63] & 0.0004 & -- & 179 / 113 \\
    Excl.\ 112 Shared Videos ($N{=}4{,}647$, $K{=}760$) & 64.82 & 66.60 & +1.79 & [+0.84, +2.72] & 0.0002 & -- & 279 / 196 \\
    Excl.\ Dual-PFA Shared Videos ($N{=}6{,}042$, $K{=}863$) & 64.75 & 66.80 & +2.05 & [+1.21, +2.92] & $<$0.0001 & -- & 375 / 251 \\
    Excl.\ 9 Near-Parity Clips ($N{=}6{,}282$) & 65.31 & 67.32 & +2.01 & [+1.18, +2.84] & $<$0.0001 & -- & 390 / 264 \\
    \bottomrule
  \end{tabular}
\end{table*}

\begin{table*}[t]
  \centering
  \caption{Extended four-benchmark boundary ledger ($N = 7{,}102$) and AVCD Pareto comparison ($N = 550$: Daily-Omni 200, Video-MME 150, WorldSense 200) on Qwen2.5-Omni-7B.}
  \label{tab:s2_boundary_avcd}
  \footnotesize
  \setlength{\tabcolsep}{4.8pt}
  \begin{tabular}{@{}lccccc@{}}
    \toprule
    \textbf{Evaluation Split / Comparison Arm} & \textbf{$N$} & \textbf{Acc. (\%)} & \textbf{$\Delta$ (pp)} & \textbf{$p_{\mathrm{vid}}$} & \textbf{Latency / Regime Note} \\
    \midrule
    Daily-Omni (Short, $r < 1$) & 1,197 & \NumQwenTwoDoProcal & \NumQwenTwoDoProcalD & 0.0128 & 99.9\% (1,196/1,197) $r < 1$ \\
    Video-MME (Short--Long) & 900 & \NumQwenTwoVmProcal & +1.11 & 0.1672 & 59\% $r \ge 4$ audio-flooded \\
    WorldSense ($<0.5$: \NumWsLowBspcD, $0.5\text{--}1$: \NumWsMidLowProcalD) & 3,168 & 44.22 & \NumWsD & 0.5340 & 45\% $r<1$, 44\% $1\le r<4$, 11\% $r\ge 4$ \\
    Video-Holmes (Text-Heavy) & 1,837 & 43.60 & \NumVhD & 0.8264 & Median $r = \NumVhMedianR$, 0\% $r \ge 4$ \\
    \rowcolor{ProTint}
    \textbf{Four-Benchmark Pooled Total} & \textbf{7,102} & \textbf{\NumFourBenchProcal} & \textbf{\NumFourBenchD} & \textbf{\NumFourBenchP} & Base \NumFourBenchBase\% (263/229 W/L) \\
    \midrule
    AVCD Pareto: Base (1$\times$) & 550 & 51.27 & Ref. & Ref. & \NumAvcdBaseMs\,ms \\
    AVCD Pareto: B-SPC Early-50\% (1$\times$) & 550 & \NumAvcdBspcAcc & \NumAvcdBspcD & \NumAvcdBspcP & \NumAvcdBspcMs\,ms (\NumAvcdLatencyOverheadPct\%) \\
    AVCD Pareto: AVCD ($\alpha=0.5$, 4-pass) & 550 & \NumAvcdLowAcc & +0.36 & 0.6330 & \NumAvcdFourxMs\,ms (\NumAvcdSlowdownVsBase$\times$ vs.\ Base) \\
    AVCD Pareto: AVCD ($\alpha=2.5$, 4-pass) & 550 & \NumAvcdHighAcc & \NumAvcdHighD & 0.0006 & \NumAvcdFourxMs\,ms (\NumAvcdSlowdownVsBase$\times$ vs.\ Base) \\
    \rowcolor{ProTint}
    AVCD Pareto: B-SPC + AVCD ($\alpha=2.5$) & 550 & \NumAvcdStackAcc & \NumAvcdStackD & $<$0.0001 & $\approx 5{,}200$\,ms, marg.\ \NumAvcdStackMargD\,pp ($p{=}\NumAvcdStackMargP$, n.s.) \\
    \bottomrule
  \end{tabular}
\end{table*}

\begin{table*}[t]
  \centering
  \caption{Multi-token open-ended generation (48-token greedy decoding, $N = 680$) and Gemma-4 Video-MME loop dissection.}
  \label{tab:s3_openended}
  \footnotesize
  \setlength{\tabcolsep}{4.6pt}
  \begin{tabular}{@{}lcccccc@{}}
    \toprule
    \textbf{Model / Benchmark} & \textbf{$N$} & \textbf{Base} & \textbf{ProCal} & \textbf{$\Delta$ (pp)} & \textbf{Rep-4 (Base $\to$ Cal)} & \textbf{Diagnostic Note ($p_{\mathrm{vid}}$)} \\
    \midrule
    Qwen2.5-7B / Daily-Omni & 200 & 58.50 & 58.00 & \NumGenQwenDoD & $0.0007 \to 0.0003$ & Fluent, 28.6 $\to$ 27.2 tok ($p=0.93$) \\
    Qwen2.5-7B / Video-MME & 150 & 56.67 & 60.00 & \NumGenQwenVmD & $0.0000 \to \NumGenQwenMaxRep$ & Fluent, 23.4 $\to$ 21.5 tok ($p=0.27$) \\
    Qwen2.5-7B / WorldSense Hallu. & 90 & 56.67 & 58.89 & \NumGenQwenHalluD & $0.0003 \to 0.0003$ & Reduced hallucination ($p=0.60$) \\
    \midrule
    Gemma-4-12B / WorldSense Hallu. & 90 & 41.11 & 44.44 & \NumGenGemHalluD & $0.0004 \to 0.0008$ & Reduced hallucination ($p{=}0.453$) \\
    Gemma-4-12B / Video-MME (Raw) & 150 & \NumGenGemVmBase & \NumGenGemVmProcal & \NumGenGemVmD & $\NumGenGemRepBase \to \NumGenGemRepProcal$ & Loops/NONE cut $44 \to 13$ (31/9) \\
    \rowcolor{ProTint}
    Gemma-4-12B / Video-MME (Paired) & \NumGenGemPairedN & \NumGenGemPairedAcc & \NumGenGemPairedAcc & 0.00 & Valid both arms & Matched 64/102 valid accuracy \\
    \bottomrule
  \end{tabular}
\end{table*}

\begin{table*}[t]
  \centering
  \caption{White-box attention mass (\%) across three architectures: Qwen2.5-7B and Gemma-4-12B early-50\% probes ($30+30$ clips each), plus Qwen3-Omni-30B-A3B disjoint 30-video quartiles ($n{=}5$ for $r{<}1$, $n{=}25$ for $r{\ge}1$). Mean Q1--Q2 majority retention is $96.9\% / 93.9\%$, matching the $94\%$ minimum in Fig.~\ref{fig:mech_pareto}(a).}
  \label{tab:s4_whitebox}
  \footnotesize
  \setlength{\tabcolsep}{4.0pt}
  \begin{tabular}{@{}lccccccc@{}}
    \toprule
    \textbf{Arch. / Layer Group} & \textbf{Status} & \textbf{Base A\%} & \textbf{Cal A\% ($r<1$)} & \textbf{Base V\%} & \textbf{Cal V\% ($r\ge 1$)} & \textbf{Maj. Ret. ($r{<}1 / r{\ge}1$)} & \textbf{JS} \\
    \midrule
    Q2.5-7B Early (L0--13) & Calib. & 4.84 & 9.56 (\NumWbQwenAudBoost$\times$) & 0.63 & 3.92 (\NumWbQwenVisBoost$\times$) & 79.5\% / 89.1\% & -- \\
    Gem4-12B Early (4G) & Calib. & 8.68 & 16.56 (\NumWbGemAudBoost$\times$) & 7.55 & 26.86 (\NumWbGemVisBoost$\times$) & 89.5\% / \NumWbGemMajMin\% & -- \\
    \midrule
    Q3-30B Q1 (L0--11) & Calib. & 4.21 & 4.96 (1.18$\times$) & 1.34 & 1.83 (1.37$\times$) & 97.3\% / 96.2\% & \NumWbQwenThreeJsOne \\
    Q3-30B Q2 (L12--23) & Calib. & 2.72 & 3.27 (1.20$\times$) & 1.85 & 2.52 (1.36$\times$) & 96.5\% / 91.6\% & \NumWbQwenThreeJsTwo \\
    Q3-30B Q3 (L24--35) & Uncalib. & 4.52 & 4.51 (1.00$\times$) & 1.82 & 1.78 (0.98$\times$) & 100.0\% / 99.1\% & \NumWbQwenThreeJsThree \\
    Q3-30B Q4 (L36--47) & Uncalib. & 5.18 & 5.11 (0.99$\times$) & 1.68 & 1.68 (1.00$\times$) & 98.8\% / 100.8\% & \NumWbQwenThreeJsFour \\
    \bottomrule
  \end{tabular}
\end{table*}

\begin{table*}[t]
  \centering
  \caption{Isolated RTX A6000 BF16 attention microbenchmark ($H_q=28, D=128$) over $L = 2\text{k}$--$32\text{k}$: prefill ($L_q=48$, binary MiB workspace) and single-token GQA decode ($H_{kv}=4, q_{\mathrm{len}}=1$, decimal MB output). Decode Base uses unsplit PyTorch SDPA, whereas Table~\ref{tab:hardware} Base uses native FA2, explaining end-to-end explicit-mask ($+45.3\%$) versus Triton Fused ($+1.96\%$, reusable $0.23$/$0.46$\,MB FP32 split-K buffer).}
  \label{tab:s5_kernel}
  \footnotesize
  \setlength{\tabcolsep}{4.0pt}
  \begin{tabular}{@{}rcccccc@{}}
    \toprule
    \textbf{$L$} & \textbf{Prefill Base} & \textbf{Prefix-Split} & \textbf{FlexAttn} & \textbf{Decode Base} & \textbf{Decode Explicit} & \textbf{Triton Fused (Speedup)} \\
    & (ms / MiB) & (ms / MiB) & (ms / MiB) & (ms, unsplit) & (ms) & (ms / out MB / vs.\ Explicit) \\
    \midrule
    2,048 & 0.33 / 14.2 & 0.55 / 28.2 & 0.40 / 14.4 & 0.056 & 0.115 & 0.074 / 0.007 (1.56$\times$) \\
    4,096 & 1.17 / 28.4 & 1.66 / 56.4 & 1.68 / 28.9 & 0.096 & 0.219 & 0.069 / 0.007 (3.18$\times$) \\
    8,192 & 4.89 / 56.9 & 6.07 / 112.8 & 6.73 / 57.8 & 0.180 & 0.426 & 0.069 / 0.007 (6.15$\times$) \\
    16,384 & 20.80 / 113.8 & 22.23 / 225.6 & 24.79 / 115.5 & 0.345 & 0.840 & 0.113 / 0.007 (7.44$\times$) \\
    \rowcolor{ProTint}
    \textbf{32,768} & \textbf{\NumFlexBaseMs{} / \NumFlexBaseMb} & \textbf{\NumFlexPsMs{} / \NumFlexPsMb} & \textbf{\NumFlexKernMs{} / \NumFlexKernMb} & \textbf{0.675} & \textbf{1.665} & \textbf{\NumTritonKernMs{} / \NumTritonKernMb{} (\NumTritonKernSpeedup$\times$)} \\
    \bottomrule
  \end{tabular}
\end{table*}

\begin{table*}[t]
  \centering
  \caption{Shared-prefix multi-query KV reuse versus SnapKV eviction on Video-MME-900 ($300$ videos $\times$ $3$ independent sequential questions, answers not appended; Qwen2.5-Omni-7B). Mean Turn-1 prefill is \NumMtPrefillMs\,ms, giving $29.3\times$ speedup for Base reuse and \NumMtReuseSpeedup$\times$ for ProCal. Follow-up gain over Base is $+1.83$\,pp ($p_{\mathrm{vid}} = 0.0574$). The $\pm 0.22$\,pp ($2/900$) offset versus Table~\ref{tab:main} reflects BF16 cached-prefix versus standalone prefill.}
  \label{tab:s6_multiturn}
  \footnotesize
  \setlength{\tabcolsep}{3.8pt}
  \begin{tabular}{@{}lcccccc@{}}
    \toprule
    \textbf{Multi-Turn KV Method} & \textbf{KV} & \textbf{T1} & \textbf{Follow-Up} & \textbf{All 900} & \textbf{Long} & \textbf{ProCal Margin} \\
    & (MB) & (300) & (T2+3, 600) & ($\Delta$ Base) & (300) & (All / FU $p_{\mathrm{vid}}$) \\
    \midrule
    Base (Reuse, \NumMtFuBaseMs\,ms) & 667.2 & 69.00 & 62.17 & \NumMtBaseAll{} (Ref.) & 53.33 & \NumMtProcalAllD{} ($p{=}\NumMtProcalAllP$) \\
    SnapKV-50\% (T1 Evict) & 333.6 & 68.67 & 60.67 & \NumMtSkFiftyAll{} (-1.11) & 53.33 & \NumMtProcalVsSkFiftyAllD{} / \NumMtProcalVsSkFiftyFuD{} ($p{=}\NumMtProcalVsSkFiftyFuP$) \\
    SnapKV-25\% (T1 Evict) & 166.8 & 68.67 & 57.83 (\NumMtSkTwentyFiveFuD) & \NumMtSkTwentyFiveAll{} (-3.00) & 53.67 & \NumMtProcalVsSkTwentyFiveAllD{} / \NumMtProcalVsSkTwentyFiveFuD{} ($p{<}0.0001$) \\
    B-SPC (0-Evict Reuse) & 667.2 & 70.00 & 63.83 (+1.67) & 65.89 (+1.44) & 57.00 & $p{=}0.0402$ vs.\ Base \\
    \rowcolor{ProTint}
    \textbf{ProCal (\NumMtFuProcalMs\,ms)} & \textbf{667.2} & \textbf{70.00} & \textbf{64.00 (+1.83)} & \textbf{\NumMtProcalAll{} (\NumMtProcalAllD)} & \textbf{57.00} & \textbf{\NumMtReuseSpeedup$\times$ vs.\ Turn-1 prefill} \\
    \bottomrule
  \end{tabular}
\end{table*}

\begin{table*}[t]
  \centering
  \caption{Extended four-benchmark boundary ledger on Gemma-4-12B-IT across ratio-stratified WorldSense, Video-Holmes, and pooled splits. `Const' applies a fixed $+1.0$ shift on the same 4 global layers, slightly lowering balanced $1\text{--}2$ clips where $|\log r|\approx 0$. Qwen2.5 natural WorldSense shares are $44.67\%$ for $r<1$ and $28.25\%$ for $1\le r<2$ (Fig.~\ref{fig:teaser}(b)). Upper buckets take $16.13\%$ for $2\le r<4$ and $10.95\%$ for $r\ge 4$. Reweighting gives IPW $+1.67$\,pp ($+1.52$\,pp over 5 buckets) and $+1.65$\,pp across four benchmarks. High-ratio $r\ge 4$ gains ($p_{\mathrm{vid}} = 0.0378$, 5-bucket $p_{\mathrm{Holm}} = 0.189$) persist at $+6.90$\,pp on the $145/161$ uncapped clips.}
  \label{tab:s7_gemma4_ext}
  \footnotesize
  \setlength{\tabcolsep}{4.8pt}
  \begin{tabular}{@{}lcccccc@{}}
    \toprule
    \textbf{Gemma-4-12B Split / Ratio Bucket} & \textbf{$N$ ($K$)} & \textbf{Base} & \textbf{Const} & \textbf{B-SPC} & \textbf{ProCal} & \textbf{ProCal $\Delta$ ($p_{\mathrm{vid}}$, W/L)} \\
    \midrule
    WorldSense Strat. (All $r$) & 906 (467) & 42.83 & 44.37 & 44.15 & 45.03 & \NumGemWsProcalD{} ($p{=}\NumGemWsProcalP$, 55/35) \\
    \quad WorldSense $r < 0.5$ & 192 (99) & 42.71 & 40.62 & 39.06 & 43.75 & +1.04 ($p{=}0.7908$, 14/12) \\
    \quad WorldSense $0.5 \le r < 1.0$ & 187 (92) & 42.78 & 43.85 & 43.32 & 42.78 & 0.00 ($p{=}1.0000$, 9/9) \\
    \quad WorldSense $1.0 \le r < 2.0$ & 193 (104) & 45.08 & 44.04 & 46.11 & 46.11 & +1.04 ($p{=}0.5274$, 4/2) \\
    \quad WorldSense $2.0 \le r < 4.0$ & 173 (85) & 43.93 & 43.93 & 45.09 & 45.09 & +1.16 ($p{=}0.5354$, 4/2) \\
    \quad WorldSense $r \ge 4.0$ & 161 (87) & 39.13 & 50.31 & 47.83 & 47.83 & \NumGemWsLongD{} ($p{=}\NumGemWsLongP$, 24/10) \\
    Video-Holmes Strat. (All $r$) & 505 (74) & 45.94 & 45.54 & 45.94 & 45.54 & \NumGemVhProcalD{} ($p{=}\NumGemVhProcalP$, 12/14) \\
    \rowcolor{ProTint}
    \textbf{Gemma-4 4-Bench Pooled} & \textbf{3,508 (1,413)} & \textbf{\NumGemFourBenchBase} & \textbf{--} & \textbf{57.87} & \textbf{\NumGemFourBenchProcal} & \textbf{\NumGemFourBenchD{} ($p{=}\NumGemFourBenchP$, 218/145)} \\
    \bottomrule
  \end{tabular}
\end{table*}

\begin{table*}[t]
  \centering
  \caption{Fine-grained task attribution on Daily-Omni across three architectures ($1{,}197 \times 3$ runs, where videos can span multiple tasks), WorldSense task contrasts on Qwen2.5-7B, and pure-CPU keyframe grounding on Video-Holmes ($N=1{,}629$, excluding 208 clips without audio or timestamp labels). `vs.\ Rand-NMS' averages 100-trial Monte Carlo random NMS with seed~42.}
  \label{tab:s8_tasks}
  \footnotesize
  \setlength{\tabcolsep}{4.8pt}
  \begin{tabular}{@{}lccccc@{}}
    \toprule
    \textbf{Task Category / Grounding Protocol} & \textbf{$N$ ($K$)} & \textbf{Base/RMS} & \textbf{ProCal/Voc.} & \textbf{$\Delta$ (pp)} & \textbf{$p_{\mathrm{vid}}$ / Note} \\
    \midrule
    Daily-Omni 3-Arch: Event Sequence & 918 (301) & 55.56 & 59.69 & \NumDoTaskEvSeqD & \NumDoTaskEvSeqP{} (95/57) \\
    Daily-Omni 3-Arch: Context Understanding & 579 (193) & 58.20 & 61.83 & \NumDoTaskCtxD & \NumDoTaskCtxP{} (48/27) \\
    Daily-Omni 3-Arch: AV Event Alignment & 714 (236) & 51.68 & 54.76 & \NumDoTaskAvAlignD & \NumDoTaskAvAlignP{} (69/47) \\
    Daily-Omni 3-Arch: Comp. / Infer. / Reason. & 1,380 (363) & 76.30 & 77.10 & +0.80 & Neutral (text-heavy) \\
    \midrule
    WorldSense (Q2.5): Event Recognition & 122 (116) & 56.56 & 60.66 & \NumWsTaskEvRecD & 0.1226 (11/6) \\
    WorldSense (Q2.5): Audio Source Loc. & 120 (117) & 40.00 & 43.33 & \NumWsTaskAudLocD & 0.2664 (14/10) \\
    WorldSense (Q2.5): Temporal Localization & 168 (162) & 29.76 & 25.60 & \NumWsTaskTempLocD & 0.1112 (PFA grid shift) \\
    \midrule
    \rowcolor{ProTint}
    \textbf{VH-1837 CPU Hit@3 (RMS $\to$ Vocal)} & \textbf{1,629 (267)} & \textbf{\NumVhCpuRmsHit} & \textbf{\NumVhCpuVocalHit} & \textbf{+10.44} & \textbf{\NumVhCpuVsRmsP{} (vs.\ Rand-NMS +6.72)} \\
    \bottomrule
  \end{tabular}
\end{table*}